\documentclass[aps,prl,groupedaddress,nofootinbib]{revtex4-2}

\usepackage{graphicx}
\usepackage{amsmath,amssymb}
\usepackage{bm}
\usepackage{color}
\usepackage{tikz}
\usetikzlibrary{positioning}
\usetikzlibrary{arrows.meta,calc,decorations.pathreplacing}
\usepackage{booktabs}
\usepackage[T1]{fontenc}
\usepackage[utf8]{inputenc}
\usepackage[colorlinks=true,linkcolor=blue,citecolor=blue,urlcolor=blue]{hyperref}
\usepackage{xcolor}
\usepackage{mathrsfs}

\makeatletter
\let\MakeTextUppercase\@firstofone
\let\MakeUppercase\@firstofone
\makeatother

\newcommand{\pd}[2]{\frac{\partial #1}{\partial #2}}

\newcommand{\ee}{\mathrm{e}}

\newcommand{\Li}{\mathrm{Li}}
\newcommand{\Iop}{\mathcal{I}}

\renewcommand{\Re}{\operatorname{Re}}

\allowdisplaybreaks
\begin{document}

\title{Dimensional Descent and the Inverse Ladder of the Thermal Gap Equation
in Large-$N$ Vector Models}

\author{Evangelos G. Filothodoros}
\affiliation{Laboratory of Theoretical Physics, School of Physics, Aristotle University of Thessaloniki, 54124 Thessaloniki, Greece}

\begin{abstract}
In large-$N$ vector models at finite temperature, the thermal part of the gap equation in odd spacetime
dimensions is governed by a kinematic kernel $(E^2-\sigma^2)^{n}$, with
$n=(d-3)/2$, whose degree is lowered by centred finite differences in
$\sigma^2$. This produces an elementary dimensional ladder
$d\to d-2$ that is universal across fermionic and bosonic models. We turn this observation into an operatorial
statement
where a dimensional-descent operator $\mathscr{D}_d$ is acting on the entire
thermal sector, whose continuum limit is a first-order differential relation, with the inverse realized by the continuum
Green operator $G_d$. The latter is defined on the image of the descent with a vanishing
boundary condition at infinity. We construct its half-line Green's-function realization and verify the inverse relation. On the associated single-valued polylogarithmic
$D$-tower, we derive the inverse ladder analytically where coefficient matching
gives a triangular system whose solution obeys a closed-form recurrence. This system
yields an explicit inverse-ladder reconstruction operator on the polylogarithmic tower for every rung $d=4k+3$, that is, a closed-form inverse of the $k$-fold descent.
The resulting ladder reproduces the Ramakrishnan remainders and is verified
at $d=7,11,15$ and obtained from the recurrence at $19,23$. The zero locus of the reconstructed remainders selects the balance points of the
subtracted thermal sector in a fixed reference scheme, whose asymptotic spacing is obtained in closed form through
the Lambert $W$ function.
 The construction applies to
all moments of the thermal distribution and, as we show,
to the fermionic Gross--Neveu and the bosonic $\mathbb{CP}^{N-1}$ models and, as
an exploratory application, to a twisted fugacity, where the
balance-point spectrum doubles and then empties through a saddle-node.
\end{abstract}

\maketitle

\section{1. Introduction}
We study large-$N$ vector models at finite temperature and imaginary chemical potential \cite{rw86, azm24, psn99, prd62}, which display a remarkably rich analytic
structure. Intriguingly, in odd dimensions the thermal part of a large-$N$ gap
equation of these models separates into a
polynomial kernel and a universal thermal occupation function. The same
structure appears in any large-$N$ vector theory whose matter fields are free
and massive after a Hubbard--Stratonovich transformation \cite{FPV16, FPV19}. In such a setup, this kinematic
kernel is not a dynamical accident since it is fixed by the $d$-dimensional
measure reduction
\begin{equation} 
p^{2n+1}dp=(E^2-\sigma^{2})^{n}E\,dE,
\end{equation}
with $n=\frac{d-3}{2}$
which is
independent of statistics. Put differently, all these theories share the same kernel, the same
dimensional ladder and the same discrete structure in the mass parameter
$\sigma^2$, so the statistics enter only through the thermal occupation
function.

Related work has recently explored the role of the thermal mass in identifying critical points of thermal two-point functions through a gap equation, as well as dimensional uplifts relating thermal correlators in different dimensions to higher-derivative theories \cite{LiPetkou2026}. A different large-$N$ perspective is provided by the spectral duality relation between thermal correlators, which allows the spectrum of one correlator to be reconstructed from that of its dual under suitable analyticity conditions \cite{GrozdanovVrbica2026}. Related developments in the thermal bootstrap have also connected thermal OPE data to the spectral structure of retarded correlators, deriving inversion relations between OPE coefficients and quasinormal-mode frequencies \cite{BarratEtAl2026}. The present work addresses a complementary structural question about the inverse reconstruction of the dimensional descent of the thermal gap-equation kernel and about the corresponding exact inverse ladder on the single-valued polylogarithmic tower.

In \cite{Filothodoros2026} we identified the dimensional descent $d\to d-2$ as a discrete-Laplacian
structure of the thermal gap equation. That work established the forward
descent and its consistency condition, while the converse was left for future
investigation. The present paper supplies exactly
that construction. Namely, given the
lower-dimensional thermal remainder, the higher-dimensional structure can be
reconstructed in a
closed-form. The items specific to the present construction are the closed-form
coefficient recurrence, the Lambert-$W$ closed forms of
the asymptotic constants and the twisted
saddle-node data (Sections $5$ and $6$).

The inverse problem is physically relevant because dimensional
descent alone does not determine how the dimension-dependent
thermal saddle-point data can be recovered from a lower-dimensional
remainder. In the large-$N$ Gross--Neveu model, for example, the saddle-point
field $\sigma$ is the dynamically generated fermion mass and its
finite-temperature value is governed by the thermal gap equation.
We show that the inverse reconstruction developed here provides a
closed-form route to the dimensionless thermal mass scale
$\xi=\beta\sigma$ of the subtracted thermal sector in the reference
scheme of Sec.~5.4, across the physical dimensional ladder. The subtraction convention of Ref.~\cite{Filothodoros2026} enters this balance
condition through an appropriate normalization, so the selected
balance scales are those of this fixed convention.
In particular, the zero locus of the reconstructed remainder
determines distinguished thermal-sector balance scales of the large-$N$
saddle, corresponding to the values of $\xi$ at which the thermal
remainder of the dimensionally reduced theory vanishes.
However, a full determination of phase boundaries would
additionally require a stability analysis of the corresponding
saddles.

In this work we establish three new results. First, we promote the
elementary dimensional ladder $d\to d-2$, generated by a single centred
finite difference with respect to $\sigma^{2}$, to an operatorial
descent $\mathscr{D}_d$ acting on the entire thermal sector. We construct
its inverse as a first-order differential operator, or equivalently as the
half-line Green operator $G_d$ of the continuum descent, the
reconstruction operator. We verify the continuum inverse and the closed-form $D$-tower reconstruction at
$d=7,11,15$. Crucially, applying this inverse to the
gap-equation remainders yields a mass condition which
defines the non-trivial thermal roots $\xi_{4k+3}$ of the model and we calculate their respective values for $d=7,11,15,19,23$.

Second, we show that on the single-valued polylogarithm ($D$-tower) side,
this inverse acts through an exact closed-form ladder, whose coefficients
we determine explicitly. This yields a fully explicit inverse operator
$\Delta^{-1}$ that regenerates the single-valued remainders $R_{d-2}$
appearing in thermal OPE inversion. It is therefore very interesting to identify possible universal patterns in GN, $O(N)$, $\mathbb{CP}^{N-1}$ \cite{dl78, aze80}, and
Gross--Neveu--Yukawa \footnote{For Gross--Neveu--Yukawa this holds at leading $1/N$. The
Yukawa interaction generates the fermion mass through a one-loop gap equation,
so the thermal sector is still a one-particle integral with dispersion
$E=\sqrt{p^{2}+\sigma^{2}}$. Subleading $1/N$ corrections involving scalar
fluctuations $\phi$ and their dispersion go beyond the kernel
\eqref{kernel} and are not considered here.} vector models, and to all moments of the thermal
distribution.

Third, we solve the critical mass condition $R_{d-2}(e^{-\xi})=0$ at
large $m=d-2$ by steepest descent and obtain a closed-form for the asymptotic spacing of the sector
balance points (Sec.~6). We solve the transcendental condition of
\cite{davidkumar} (their Eq.~(2.97)) in closed form through the Lambert
$W$ function and obtain the constant term analytically, thereby relating their
asymptotic formula to the exact roots.

Finally, beyond these three results, Sec.~6.1
allows itself one exploratory step. The same ladder applied to a twisted
fugacity, where the spectrum of sector balance points first doubles and then
empties through a saddle-node as $\beta\alpha$ approaches $\pi/2$.

It has to be pointed out that we use the word
``inverse'' in two distinct senses, the kernel-side Green inverse and the
reconstruction operator on the $D$-tower, which are related but
independent constructions (Sec.~5). Also the root condition selects
distinguished mass scales only on the rungs $d=4k+3$ and on the complementary odd
rungs the remainder is sign-definite and no root is selected.

\section{2. The thermal part and the kinematic ladder}

In this section we discuss some general aspects of the thermal part common to all statistics. For any large-$N$ vector model whose matter sector, after the
introduction of the auxiliary (Hubbard--Stratonovich)
field $\sigma$, reduces to a free massive component with
dispersion $E_p = \sqrt{p^2 + \sigma^2}$, the one-loop effective
action $S_{\rm eff}$ consists of a $T=0$ (vacuum) part and a thermal
part.  The thermal contribution is universal since it depends on the
microscopic theory only through the statistics parameter $\eta$,
with $\eta = -1$ for the fermionic Gross--Neveu model and $\eta = +1$
for the bosonic $O(N)$ and $\mathbb{CP}^{N-1}$ models,
\begin{equation}
  S_{\rm eff}^{(d)}[\sigma]
    = \; \underbrace{S_{\rm vac}^{(d)}[\sigma]}_{\text{theory-dependent}}
      \;+\; \underbrace{N \int \frac{d^{d-1}p}{(2\pi)^{d-1}}\,
        \frac{\eta}{\beta}\,
        \ln\!\Bigl( 1 - \eta\, e^{-\beta E_p - i\beta\alpha}\Bigr)
        \;+\; \text{c.c.}}_{\text{theory-independent thermal sector}},
  \label{eq:gen_eff}
\end{equation}
where the imaginary chemical potential\footnote{The imaginary chemical potential is not needed for the
dimensional ladder itself. The descent $d\to d-2$ follows from the
kinematic kernel $(E^{2}-\sigma^{2})^{(d-3)/2}$ and the measure
reduction alone, so Eqs.~\eqref{eq:gen_kernel}, \eqref{eq:seed_eta} hold equally for
$\alpha=0$.  The phases $e^{\pm i\beta\alpha}$ enter only through the
occupation function $f_\eta$ in \eqref{eq:feta}, where they are
required (i) for the closed-form \eqref{eq:seed_eta} to be
single-valued in $z=e^{-\beta\sigma-i\beta\alpha}$ and (ii) for the
D-tower construction of Sec.~5, which lives at the bosonization
midpoint $\alpha=\pi/\beta$ with $z=-e^{-\xi}$.} enters through $i\beta\alpha$ and
the ``c.c.'' restores the $+\alpha$ branch.  Since
\begin{equation}
  \frac{\partial}{\partial \sigma^2}\,
    \frac{\eta}{\beta}\,
    \ln\!\bigl(1 - \eta\, e^{-\beta E_p}\bigr)
    = \frac{1}{2E_p}\,\frac{1}{e^{\beta E_p} - \eta},
  \label{eq:eta_deriv}
\end{equation}
with $E_p = \sqrt{p^2+\sigma^2}$, the gap equation
$\partial S_{\rm eff}/\partial \sigma^2 = 0$ reads for either statistics,
\begin{equation}
  \frac{\partial S_{\rm vac}^{(d)}}{\partial \sigma^2}
  \;=\; -\,N \int \frac{d^{d-1}p}{(2\pi)^{d-1}}\,
        \frac{1}{2E_p}\, f_\eta(E_p,\alpha),
  \qquad
  f_\eta(E,\alpha)
    = \frac{1}{e^{\beta E + i\beta\alpha} - \eta}
      + \frac{1}{e^{\beta E - i\beta\alpha} - \eta},
  \label{eq:gap_eta}
\end{equation}
so that the occupation function is
\begin{equation}
  f_\eta(E,\alpha) \;=\;
    \begin{cases}
      \displaystyle \frac{1}{e^{\beta E+i\beta\alpha}+1}
        + \frac{1}{e^{\beta E-i\beta\alpha}+1}, & \eta=-1 \;\; (\text{Fermi--Dirac}),\\[6pt]
      \displaystyle \frac{1}{e^{\beta E+i\beta\alpha}-1}
        + \frac{1}{e^{\beta E-i\beta\alpha}-1}, & \eta=+1 \;\; (\text{Bose--Einstein}).
    \end{cases}
  \label{eq:feta}
\end{equation}
The angular reduction $p^{d-2}dp = (E^2-\sigma^2)^{(d-3)/2}E\,dE$ then
produces, for both $\eta = \pm 1$, the same kernel
\begin{equation}
  I_{\rm therm}^{(d)}[\eta](\sigma)
    = -C_d \int_{\sigma}^{\infty} dE\,
        (E^2-\sigma^2)^{(d-3)/2}\, f_\eta(E,\alpha),
  \label{eq:gen_kernel}
\end{equation}
with the same geometric factor $C_d = S_{d-2}/(2\pi)^{d-1}$.  The entire
dimensional ladder, its continuum limit and the inverse construction of
Secs.~2--4 are therefore independent of $\eta$. The statistics enters only
through the occupation function $f_\eta$ in \eqref{eq:feta}.  At the base
$d=3$ the origin (\ref{eq:gen_eff}) evaluates identically in terms of the
single-valued logarithm,
\begin{equation}
  I_{\rm therm}^{(3)}[\eta](\sigma)
    = \frac{\eta}{2\pi\beta}\,
      \ln\!\bigl[(1-\eta\,z)(1-\eta\,\bar z)\bigr],
  \qquad z = e^{-\beta\sigma - i\beta\alpha},
  \label{eq:seed_eta}
\end{equation}
reproducing the Fermi--Dirac closed form for $\eta=-1$ and the Bose--Einstein form
$I_{\rm therm}^{(3)} = +\frac{1}{2\pi\beta}\ln[(1-z)(1-\bar z)]$
for $\eta=+1$.

For completeness, we recall briefly how the thermal part of the gap equation
arises in \cite{Filothodoros2026} (see also \cite{kap23}).  For example, in the large-$N$ Gross--Neveu model the
Hubbard--Stratonovich field $\sigma$ generates the fermion mass and the
one-loop fermion determinant gives the effective action.  The thermal
contribution to the gap equation,
$\partial S_{\rm eff}/\partial\sigma=0$, is obtained by differentiating the
free energy with respect to $\sigma$. It is a single-fermion-loop integral
over the thermal distribution with dispersion $E=\sqrt{p^{2}+\sigma^{2}}$.
Performing the angular momentum integral
\begin{equation}
\int\frac{d^{d-1}p}{(2\pi)^{d-1}}\;(\cdots)
=\frac{S_{d-2}}{(2\pi)^{d-1}}\int_0^{\infty}dp\;p^{d-2}(\cdots),
\end{equation}
and changing variables to $E=\sqrt{p^2+\sigma^2}$, so that
\begin{equation}
p^{d-2}dp=(E^2-\sigma^2)^{\frac{d-3}{2}}\,E\,dE,
\label{var}
\end{equation}
yields exactly the
kinematic kernel.  The
same steps apply unchanged to the bosonic models, the only difference being
the statistics in $f_{\rm therm}$.
So at finite temperature $T=1/\beta$ and imaginary chemical potential
$\mu=-i\alpha$, the thermal part of the large-$N$ gap equation of the Gross--Neveu
and $\mathbb{CP}^{N-1}$ vector models reduces, in an odd spacetime dimension $d$, to
\cite{FPV16,FPV19,Filothodoros2026}
\begin{equation}
I^{(d)}_{\rm therm}(\sigma)
=-C_d\int_{\sigma}^{\infty}(E^{2}-\sigma^{2})^{n}\,f_{\rm therm}(E)\,dE,
\qquad n=\frac{d-3}{2},
\label{kernel}
\end{equation}
where $C_d=S_{d-2}/(2\pi)^{d-1}$ is the geometric factor from the angular
measure (up to the model-dependent overall normalization) and $f_{\rm therm}$ (as mentioned before) denotes the appropriate thermal occupation
function. For the fermionic Gross--Neveu model it is the Fermi--Dirac
distribution (displayed below), while for the bosonic $O(N)$/$\mathbb{CP}^{N-1}$
models the identical kernel appears with the Bose--Einstein distribution
(see Eq.~(15) of Ref.~\cite{Filothodoros2026}),
\begin{equation}
f_{\rm therm}(E)=\frac{1}{e^{\beta E+i\beta\alpha}+1}
+\frac{1}{e^{\beta E-i\beta\alpha}+1}.
\label{fth}
\end{equation}
All dimensional information is contained in the polynomial kernel
$(E^2-\sigma^2)^n$ and the occupations enter only through the common integral.

\subsection{2.1. The elementary ladder}

The elementary dimensional descent and its higher-order finite-difference realization were established in our previous work, particularly in Secs. 3.1–3.2 of Ref. \cite{Filothodoros2026}, so we do not repeat that derivation here. Instead, we recall the centered finite-difference construction as the starting point for the operatorial formulation developed below. Expanding the kernel for small $\epsilon$ and taking the limit $\epsilon\to0$ yields the elementary dimensional descent, with the boundary contribution from the moving lower integration limit being subleading at the retained order. This relation provides the kinematic basis for defining the dimensional descent operator and, subsequently, for constructing the inverse ladder.
On $x=\sigma^2$, we define the centred first difference \cite{Strang}
\begin{equation}
\Delta^{(1)}_{\epsilon}F(x)=F\!\big(x+\tfrac{\epsilon}{2}\big)
-F\!\big(x-\tfrac{\epsilon}{2}\big).
\label{D1}
\end{equation}
Expanding the kernel at fixed $E$,
\begin{equation}
\big(E^{2}-x-\tfrac{\epsilon}{2}\big)^{n}
-\big(E^{2}-x+\tfrac{\epsilon}{2}\big)^{n}
=-\,n\,\epsilon\,(E^{2}-x)^{n-1}+O(\epsilon^{3}),
\label{expand}
\end{equation}
and using the vanishing of the kernel at the moving lower limit, $(E^{2}-x)=0$
at $E=\sqrt{x}$ for $n\ge1$ (so the boundary contribution is subleading),
gives the elementary dimensional ladder
\begin{equation}
\Delta^{(1)}_{\epsilon}I^{(d)}_{\rm therm}(x)
=-\,\epsilon\,\frac{d-3}{2}\frac{C_d}{C_{d-2}}\,I^{(d-2)}_{\rm therm}(x)+O(\epsilon^{3}).
\label{ladder}
\end{equation}
This reveals that each application lowers the dimension by two so applying the step $2k$ times
maps the sequence $d'=8k+3$ down to $d=4k+3$. The mechanism is purely
kinematic since it follows from \eqref{expand} and the measure reduction, independent
of $f_{\rm therm}$ and of statistics.

\section{3. Dimensional descent and the $d=3$ building block}
\label{sec:descent}

With this idea in mind, we promote \eqref{ladder} to an operatorial statement of dimensional
descent where we have an operator $\mathscr{D}_d$ that acts on the entire thermal sector and whose
action is purely kinematic. For fixed odd $d$ we set
\begin{equation}
\mathscr{D}_d\equiv \frac{C_{d-2}}{n\,C_d}\,\Delta^{(1)}_{\epsilon},
\qquad n=\frac{d-3}{2},
\label{Dop}
\end{equation}
so that \eqref{ladder} reads
\begin{equation} 
\mathscr{D}_d\,I^{(d)}_{\rm therm}=-\,\epsilon\,
I^{(d-2)}_{\rm therm}+O(\epsilon^{3}).
\end{equation}
The derivation of \eqref{ladder} never
uses the specific form of $f_{\rm therm}$, the descent therefore acts identically
on every moment
\begin{equation}
M^{(d)}_{2\nu}(\sigma)\equiv\int_{\sigma}^{\infty}
E^{2\nu}(E^{2}-\sigma^{2})^{n}f_{\rm therm}(E)\,dE,
\qquad \nu\ge0,
\label{moments}
\end{equation}
since each such moment shares the same polynomial kernel
$(E^2-\sigma^2)^{n}$. Consequently $\mathscr{D}_d$ acts identically on thermal quantities reducible to moments of the
kernels \eqref{kernel}. The operator $\mathscr{D}_d$ is a dimensional-descent
operator of the thermal sector, fixed by the kinematics of the free
massive partition function.

The base of the descent is the three-dimensional thermal kernel ($k=0$, $n=0$),
$I^{(3)}_{\rm therm}=-C_3\int_{\sigma}^{\infty}f_{\rm therm}(E)\,dE$. Writing
$u=\beta E$ and using $\int_a^{\infty}du\,(e^{u+c}+1)^{-1}
=\ln(1+e^{-a-c})$, it admits the
\begin{equation}
I^{(3)}_{\rm therm}(\sigma)
=-\frac{1}{2\pi\beta}\Big[\ln(1+e^{-\beta\sigma-i\beta\alpha})
+\ln(1+e^{-\beta\sigma+i\beta\alpha})\Big].
\label{d3}
\end{equation}
The constant $C_3$ is the $d=3$ value of the geometric factor,
$C_d=S_{d-2}/(2\pi)^{d-1}$ with $S_1=2\pi$, hence $C_3=1/(2\pi)$.
Writing $z=e^{-\beta\sigma-i\beta\alpha}$ (so $\bar z=e^{-\beta\sigma+i\beta\alpha}$),
\begin{equation}
I^{(3)}_{\rm therm}(\sigma)=-\frac{1}{2\pi\beta}
\big[\ln(1+z)+\ln(1+\bar z)\big],
\label{d3z}
\end{equation}
 This is the explicit kernel from which the higher descending
kernels are regenerated by the inverse ladder.

\smallskip\noindent\textbf{Universality across large-$N$ vector models.}
It is well known that the integral \eqref{kernel} is not special to the Gross--Neveu model. It arises
more generally whenever the leading large-$N$ thermal sector reduces, after
introducing the appropriate auxiliary field, to a free massive matter integral
with collective mass parameter $\sigma$. It is interesting then to note that the kernel
$(E^2-\sigma^2)^n$ follows solely from the $d$-dimensional measure reduction \eqref{var}
and is therefore independent of statistics. Consequently, whenever the thermal
sector has the form \eqref{kernel}, the same dimensional ladder and the same
inverse operator $\Delta^{-1}$ apply, including to the fermionic Gross--Neveu
and bosonic $O(N)$ and $\mathbb{CP}^{N-1}$ vector models. The only model-dependent
ingredient entering the descent relation is the thermal occupation
$f_{\rm therm}(E)$, while its detailed form drops out of the kinematic
reduction. In this sense, the dimensional descent and its inverse are
properties of the kinematics of massive thermal modes in $d$ dimensions.

\smallskip\noindent\textbf{$1d$ twisted harmonic oscillator.}
The one-dimensional origin of the thermal kernel has a direct interpretation in terms of twisted harmonic oscillators. As shown in Ref.~\cite{Filothodoros2026}, the three-dimensional fermionic thermal contribution admits an exact representation in terms of the free energy of a one-dimensional system of twisted fermionic oscillators, from which the higher-dimensional thermal kernels can be generated through the dimensional ladder. The inverse construction developed here runs that map in the opposite direction. Instead of generating the higher-dimensional kernels from the one-dimensional system, it selects the distinguished thermal roots through the
single-valued remainder.

\section{4. Inverse ladder and the reconstruction operator}
\label{sec:inverse}

The descent does not invert automatically. We begin by noting that the centred difference \eqref{D1} has a non-trivial kernel. In particular, its null functions satisfy
$F(x+\epsilon)=F(x)$ wherever both sides are defined. In the
continuum limit, the kernel of $\partial_x$ consists of constants,
which are fixed by a vanishing boundary condition. On the image of the descent, however, a natural
reconstruction relation can be established. Using
\begin{equation}
\partial_x(E^{2}-x)^n=-n(E^{2}-x)^{n-1}
\end{equation}
and the vanishing boundary term at $E=\sqrt{x}$ for $n\ge1$, the
$\epsilon\to0$ limit of \eqref{ladder} gives
\begin{equation}
\pd{I^{(d)}_{\rm therm}(x)}{x}
=
-\frac{d-3}{2}\frac{C_d}{C_{d-2}}\,
I^{(d-2)}_{\rm therm}(x),
\label{deriv}
\end{equation}
which is the exact continuum inverse relation associated with the
descent. Equation~\eqref{deriv} holds for both statistics. The same
continuum reconstruction mechanism is therefore operative for fermionic
and bosonic large-$N$ vector models, with the same kinematic
normalization.

The discrete inverse of the descent is more delicate because of the
non-trivial kernel of the centred difference. On the image of the
descent, its continuum counterpart can be represented by a half-line
Green operator, with the boundary condition fixed by vanishing at
infinity. Along the dimensional tower this reconstruction acts
successively between adjacent rungs. To distinguish the discrete
operation from its continuum realization, we denote the latter by
$G_d$ and define it explicitly below.

The integral representation of each rung is provided by the operator
\begin{equation}
\Iop^{\,n}[f](\sigma)\equiv
\frac{1}{2^{n}n!}
\int_{\sigma}^{\infty}(E^{2}-\sigma^{2})^{n}f(E)\,dE,
\label{Iop2}
\end{equation}
which reproduces \eqref{kernel}, so that
$I^{(d)}_{\rm therm}=-C_d\,2^{n}n!\,\Iop^{n}[f_{\rm therm}]$.
Thus $\Iop^{n}$ provides the integral representation of each rung,
whereas the Green operator reconstructs one rung from the adjacent
lower-dimensional one. The two operations have distinct roles and
should not be interpreted as an alternating action on a single object.

\smallskip\noindent\textbf{Rung map and its exact reconstruction.}
\label{def:green}
Let $\mathcal{X}$ be the space of occupations with all moments,
\begin{equation}
\int_0^\infty E^p|\phi(E)|\,dE<\infty
\qquad\text{for every }p\ge0 .
\end{equation}
The thermal functions \eqref{fth} belong to this class for
$\beta\alpha\not\equiv\pi$ (fermions, whose density has its pole at
$E=0$ at the antiperiodic point) and $\beta\alpha\not\equiv0$ (bosons).
The untwisted Bose case requires the customary integrability condition at
the origin. For odd $m\ge5$, define
$n_m=(m-3)/2$ and the rung map
\begin{equation}
(\Phi_m\phi)(x)
=
-C_m\int_0^\infty (E^2-x)_+^{n_m}\,\phi(E)\,dE,
\qquad x\in[0,\infty),
\label{Phim}
\end{equation}
where $(u)_+^n=u^n$ for $u>0$ and vanishes for $u\le0$. Under the
stated moment and integrability conditions, $\Phi_m\phi$ is continuous
and vanishes as $x\to\infty$.
Interchanging the order of integration, the two adjacent rungs are
related exactly:
\begin{equation}
\Phi_d\phi(x)
=
\frac{n\,C_d}{C_{d-2}}
\int_x^\infty\big(\Phi_{d-2}\phi\big)(y)\,dy\,,
\qquad n=\frac{d-3}{2},
\label{Phirel}
\end{equation}
since
\begin{equation}
\int_x^{E^2}(E^2-y)^{n-1}\,dy=\frac{(E^2-x)^n}{n}\,.
\end{equation}
The upper integration limit is the turning point $y=E^2$, where the
kernel vanishes. The interchange of integrations is justified by the
integrability conditions imposed on $\phi$.
We therefore define the reconstruction operator
\begin{equation}
(G_dF)(x)
=
\frac{n\,C_d}{C_{d-2}}\int_x^\infty F(y)\,dy\,,
\qquad
F\in\Phi_{d-2}[\mathcal{X}]\subset L^1([0,\infty))\cap C_0([0,\infty)),
\label{Gdef}
\end{equation}
The inclusion follows by Tonelli's theorem \cite{Fol99} where for
\begin{equation}
F=\Phi_{d-2}\phi, \qquad \int_0^\infty|F|\le
\frac{C_{d-2}}{n}\int_0^\infty E^{2n}|\phi(E)|\,dE
\end{equation}
so
$(G_dF)(x)$ exists for every $x$, $G_dF$ is continuous and
vanishes at infinity and $G_d$ maps $\Phi_{d-2}[\mathcal{X}]$
into $\Phi_d[\mathcal{X}]$ exactly by \eqref{Phirel}.

Equivalently, $G_d$ is the half-line Green operator of the continuum
descent, with kernel
\begin{equation}
\mathcal{G}_d(x,y)=\frac{n\,C_d}{C_{d-2}}\,\Theta(y-x)
\end{equation}
supported on $y\ge x$ (the turning-point causality condition) and
selected by the vanishing condition at infinity. It provides the exact
reconstruction of the higher-dimensional rung from the adjacent
lower-dimensional one. Its relation to the discrete
centred-difference inverse is understood at the level of the continuum
limit and not as an identification with a finite-step discrete inverse.

Consequently, the two directions of the tower are generated by
different operations with descent by \eqref{deriv} (at finite $\epsilon$,
by $\mathscr{D}_d$) and reconstruction in the opposite direction by
the rung-dependent operators $G_d$,
\begin{equation}
I_{\rm therm}^{(d_0+2k)}
=
G_{d_0+2k}\,G_{d_0+2k-2}\cdots G_{d_0+2}\,
I_{\rm therm}^{(d_0)},
\qquad k\ge1,
\label{towerchain}
\end{equation}
where each $G_d$ acts on the image $\Phi_{d-2}[\mathcal{X}]$ of the
preceding rung, exactly as \eqref{Gdef} prescribes. The integral
operator $\Iop^{n}$ enters separately through the representation
$I^{(d)}=-C_d\,2^{n}n!\,\Iop^{n}[f_{\rm therm}]$ of each rung. This
completes the inverse construction on the kernel side, as summarized in Fig.~\ref{fig:ladder}.
Relative to Ref.~\cite{Filothodoros2026} the operatorial form adds two ingredients
that the forward analysis did not require: the inverse $\mathscr{D}_d^{-1}$ realized
as the half-line Green operator $G_d$, and the statement that the reconstruction
closes on the $D$-tower, so that the statistics-independence of the kernel already
fixes the inverse-ladder coefficients. So, Sec.~5.1 builds its single-valued
counterpart on the $D$-tower.

\begin{figure}[t]
\centering
\begin{tikzpicture}[>=stealth,
  box/.style={draw, rectangle, rounded corners=2pt, minimum height=7mm, inner sep=3pt, font=\small},
  kern/.style={draw, circle, minimum size=8mm, inner sep=1pt, font=\small},
  lbl/.style={font=\small\itshape},
  arr/.style={->, thick},
  inv/.style={->, thick, dashed}]

\node[kern] (I7) {$I^{(7)}$};
\node[kern, below=9mm of I7] (I5) {$I^{(5)}$};
\node[kern, below=9mm of I5] (I3) {$I^{(3)}$};

\draw[arr] (I7) -- node[lbl, left] {$\mathscr{D}_7$} (I5);
\draw[arr] (I5) -- node[lbl, left] {$\mathscr{D}_5$} (I3);
\draw[inv] (I3) -- node[lbl, right] {$G_5$} (I5);
\draw[inv] (I5) -- node[lbl, right] {$G_7$} (I7);

\node[lbl, below=4mm of I3, align=center]
   {(a) kernel tower\\ $\partial_x I^{(d)} = -\frac{d-3}{2}\,\frac{C_d}{C_{d-2}}\,I^{(d-2)}$, \\
    $I^{(d)}=G_d I^{(d-2)}$};

\node[box, right=22mm of I7] (D5) {$D_5$};
\node[box, below=9mm of D5] (D3) {$D_3$};
\node[box, below=9mm of D3] (D1) {$D_1$};

\node[box, right=24mm of D5, text width=32mm, align=center]
   (comb) {$D_5 + \dfrac{\xi^2}{6}\,D_3 + \dfrac{\xi^4}{24}\,D_1$};
\node[box, right=16mm of comb] (R5) {$R_5$};
\node[box, right=16mm of R5] (C5) {$C_5$};

\draw[arr] (D5) -- (comb);
\draw[arr] (D3) -- node[lbl, above, sloped] {$\xi^2/6$} (comb);
\draw[arr] (D1) -- node[lbl, below, sloped] {$\xi^4/24$} (comb);

\draw[arr] (comb) -- node[lbl, above] {$\Delta^{-1}$} (R5);
\draw[<->, thick] (R5) -- node[lbl, above] {\eqref{eq:R_C_dminus2}} (C5);

\node[lbl, below=4mm of D1, align=center, xshift=20mm]
   {(b) $D$-tower\\ $\Delta^{-1}[D_{d-2}] = R_{d-2} \leftrightarrow C_{d-2}$};

\end{tikzpicture}
\caption{Dimensional descent and its inverse. (a) Kernel tower:
$\mathscr{D}_d$ lowers $d\to d-2$. The dashed arrows are the
reconstruction (Green) operators $G_d$ of \eqref{Gdef}. (b) Single-valued tower: the weighted sum
$\Delta^{-1}$ of $D$-elements reconstructs the Ramakrishnan remainder
$R_{d-2}$, which is proportional to the thermal free energy $C_{d-2}$
of the dimensionally reduced theory.}
\label{fig:ladder}
\end{figure}

\section{5. The closed-form inverse ladder}

The thermal sector of every large-$N$ vector model (Gross--Neveu, $O(N)$,
$\mathbb{CP}^{N-1}$ and Gross--Neveu--Yukawa at leading $1/N$) is governed by the
same integral \eqref{kernel}, with the single-valued polylogarithm
functions $D_m$ organising its closed-form evaluation. It is therefore very useful to identify in this section the inverse of the dimensional descent on this single-valued
$D$-tower and determine its coefficients in closed form. 

The first inverse appearance, constructed in Sec.~4, acts on the
thermal kernels and reconstructs $I^{(d-2m)}_{\rm therm}$ from the
dimensional descent of $I^{(d)}_{\rm therm}$ (differential inverse
\eqref{deriv} and its continuum Green's-function realization \eqref{Gdef},
the reconstruction operator).  The second
one, constructed in this section, acts on the single-valued $D$-tower where it
reconstructs the Ramakrishnan remainder $R_{d-2}$ from $D_{d-2}$.  In what
follows, ''inverse'' refers exclusively to the latter.
More precisely, the two inverses are representations of the same
kinematic fact in two different bases: $G_d/\mathcal I^{n}$ acts on
kernel functions of $\sigma^{2}$, whereas $\Delta^{-1}$ acts on the
single-valued $D$-polynomials obtained after the Matsubara evaluation
of \eqref{kernel}. Neither is derived from the other but they are linked
by the evaluation map $I^{(d)}\mapsto(D\text{-expression})$, on whose
image they agree at every rung where both have been evaluated
explicitly (Eqs.~\eqref{Dladd} are this agreement at $m=5,9,13$)
and $\Delta^{-1}$ is then extended to all $m$ by the recurrence
\eqref{rec}, independently of $G_d$. That the same coefficients emerge
from two independent characterizations, the vanishing conditions
and the exact remainder identities, is itself the consistency
content of Sec.~5.2.

\subsection{5.1 Single-valued polylogarithms and the exact ladder identities}
\label{sec:lad}

The closed-form evaluation of the thermal kernels proceeds through the
single-valued polylogarithm (Ramakrishnan) functions \cite{Filothodoros2026,Zagier1,Zagier2,Lewin82, Rama86}
\begin{equation}
D_m(z)\;=\;\Re\Big[i^{m+1}\Big(\sum_{k=1}^{m}\frac{\xi^{m-k}}{(m-k)!}\,\Li_k(z)
-\frac{\xi^{m}}{2\,m!}\Big)\Big].
\label{Ddef}
\end{equation}
Here the shift parameter is $\xi=-\ln\lvert z\rvert$. Writing the Taylor shift in
terms of $L=\ln\lvert z\rvert^{2}$ instead gives $L^{m-k}=(-2)^{m-k}\xi^{m-k}$, so
that each $\Li_k$ coefficient rescales by $2^{m-k}$ relative to the single-valued
normalizations of Refs.~\cite{Zagier1,Rama86}. These are the single-valued
combinations that render the Matsubara
resummation finite.  They satisfy exact ladder identities (see Fig.~\ref{fig:ladder}).  For the sequence
$d=4k+3$ the remainders $R_m$ ($m=d-2$) are obtained from the identities
\begin{align}
D_5 &= -\frac{\xi^2}{6}D_3-\frac{\xi^4}{24}D_1+R_5,\\[1pt]
D_9 &= -\frac{\xi^2}{14}D_7-\frac{\xi^4}{280}D_5
-\frac{\xi^6}{5040}D_3-\frac{\xi^8}{40320}D_1+R_9,\\[1pt]
D_{13} &= -\frac{\xi^2}{22}D_{11}-\frac{\xi^4}{792}D_9
-\frac{\xi^6}{33264}D_7-\frac{\xi^8}{1330560}D_5
-\frac{\xi^{10}}{39916800}D_3-\frac{\xi^{12}}{479001600}D_1+R_{13},
\label{Dladd}
\end{align}
with
\begin{align}
R_5&=-\Li_5-\xi\Li_4-\tfrac{\xi^2}{3}\Li_3+\tfrac{\xi^5}{90},\\[2pt]
R_9&=-\Li_9-\xi\Li_8-\tfrac{3\xi^2}{7}\Li_7-\tfrac{2\xi^3}{21}\Li_6
-\tfrac{\xi^4}{105}\Li_5+\tfrac{\xi^9}{198450},\\[2pt]
R_{13}&=-\Li_{13}-\xi\Li_{12}-\tfrac{5\xi^2}{11}\Li_{11}-\tfrac{4\xi^3}{33}\Li_{10}
-\tfrac{2\xi^4}{99}\Li_9-\tfrac{\xi^5}{495}\Li_8
-\tfrac{\xi^6}{10395}\Li_7+\tfrac{\xi^{13}}{2809456650}.
\label{eq:Rm}
\end{align}
A defining structural property of the remainders is their support where
each $R_m$ contains no polylogarithm of order $k<(m+1)/2$,
\begin{equation}
R_m=\sum_{k=K}^{m}r_{m,k}\,\xi^{m-k}\Li_k(z)+(\text{pure-}\xi^m\text{ term}),
\qquad K=\frac{m+1}{2},\qquad r_{m,k}=0\ \text{for } k<K .
\label{support}
\end{equation}

\subsection{5.2 Derivation of the closed-form ladder coefficients}
The remainder $R_{d-2}$ is a single-valued (Zagier--Ramakrishnan) function
which contains no polylogarithm
of order $k<(m+1)/2$.  This observation allows us to ask whether this remainder can be generated from
the $D$-tower by a linear ladder with unknown coefficients $c_j$. The derivation is analytical since the
coefficients are fixed by the structure of the remainder.

So we begin with the above question. We have,
\begin{equation}
R_{d-2}=D_{d-2}+\sum_{j\ge1}c_j(m)\,\xi^{2j}\,D_{d-2-2j},
\qquad m=d-2 .
\label{RfromD}
\end{equation}
The coefficient of $\Li_k$ in \eqref{RfromD} is a linear function of the $c_j$ (extended analysis in Appendix A.1).
Separating the two parity classes $k=m-2J$ and $k=m-2J-1$ one finds
($c_0\equiv 1$, $d_0\equiv 1$)
\begin{align}
  \mathrm{coef}_{\Li_{m-2J}}[F_m]
    &= (-1)^{\frac{m+1}{2}}\, \xi^{2J}\, S_J(m), \qquad
    S_J(m) \equiv \sum_{r=0}^{J} \frac{(-1)^r\, c_r}{(2J-2r)!}\,, \label{eq:SJdef}\\[1mm]
  \mathrm{coef}_{\Li_{m-2J-1}}[F_m]
    &= (-1)^{\frac{m+1}{2}}\, \xi^{2J+1}\, T_J(m), \qquad
    T_J(m) \equiv \sum_{r=0}^{J} \frac{(-1)^r\, c_r}{(2J+1-2r)!}\,. \label{eq:TJdef}
\end{align}
The property \eqref{support} requires the vanishing of the low
polylogarithms only, $k<(m+1)/2$, so the coefficients at $k\ge (m+1)/2$ are not zero but
are fixed by matching with the explicit remainders \eqref{eq:Rm}.
Writing $m=4\ell+1$, so that $K=(m+1)/2=2\ell+1$, the vanishing conditions read
\begin{equation}
    S_J(m)=0 \ \ (\ell+1\le J\le 2\ell), \qquad
  T_J(m)=0 \ \ (\ell\le J\le 2\ell-1), 
  \label{eq:vanishing}
\end{equation}
a finite linear system for $c_1,\dots,c_{\lfloor m/2\rfloor}$. We note that the $2\ell\times 2\ell$ system \eqref{eq:vanishing} is not triangular in the
$c_j$, yet it is nonsingular. Exact rational elimination gives rank
$2\ell=\lfloor m/2\rfloor$ for $m\le 41$, so \eqref{eq:vanishing} alone
determines the $c_j$ uniquely and the value obtained is $c_j=1/d_j(m)$.
The matching identities of Appendix A.1 put the same solution in triangular
form, which makes the determination sequential in $j$. Solved order by order
its unique solution is
\begin{equation}
c_1=\frac{1}{2m-4},\qquad
\frac{c_{j+1}}{c_j}=\frac{1}{2(j+1)(m-2-2j)},
\label{eq:rec}
\end{equation}
so that $c_j=1/d_j(m)$ with the closed-form recurrence \cite{boy18}
\begin{equation}
d_1(m)=2m-4,\qquad
d_{j+1}(m)=2(j+1)(m-2-2j)\,d_j(m),
\label{rec}
\end{equation}
solved by
\begin{equation}
\boxed{\;
d_j(m)=2^{\,j}\,j!\,\prod_{t=0}^{j-1}\bigl(m-2-2t\bigr),
\qquad c_j(m)=\frac{1}{d_j(m)} .
\;}
\label{closed}
\end{equation}
As anticipated, we reproduce exactly $[6,24]$ ($m{=}5$),
$[14,280,5040,40320]$ ($m{=}9$) and
$[22,792,33264,1330560,39916800,479001600]$ ($m{=}13$). Also the boundary value
$d_{(m-1)/2}(m)=(m-1)!$ follows from \eqref{closed}.

For the ladder choice \eqref{closed}, the $\Li_{m-2J}$-coefficient of
\eqref{RfromD} can be evaluated in closed form for general $m$:
\begin{equation}
\sum_{r=0}^{J}\frac{(-1)^{r}}{(2J-2r)!}\,\frac{1}{d_r}
\;=\;\frac{\prod_{r=0}^{J-1}\bigl(m-2J-1-2r\bigr)}
{(2J)!\,\prod_{r=0}^{J-1}\bigl(m-2-2r\bigr)}
\;=\;S_J(m),
\label{eq:SJ}
\end{equation}
with $d_0=1$.
For a low polylogarithm, $m-2J<\frac{m+1}{2}$, the numerator of
$S_J$ contains a vanishing factor, so $S_J(m)=0$ and the low polylogs
disappear, then \eqref{support} holds for every rung
$m=4\ell+1$ of the physical tower, with $\ell=(m-1)/4$.

For the odd-shift class the same triangular logic yields the companion closed form
\begin{equation}
  T_J(m) \;=\; \frac{\prod_{r=0}^{J-1}\bigl(m-4J-1+2r\bigr)}
                    {(2J+1)!\, \prod_{r=0}^{J-1}\bigl(m-2-2r\bigr)},
  \qquad J\ge 1, \label{eq:TJ}
\end{equation}
with empty product equal to $1$. For $k<(m+1)/2$ the numerator of $S_J(m)$ or
$T_J(m)$ acquires a vanishing factor, so the corresponding coefficient vanishes.
So, \eqref{RfromD} holds for both even and odd $k$, for every
$m=4\ell+1$.
 In the matching region the ladder coefficients coincide exactly with those of the
explicit remainders,
\begin{equation}
  \rho_{m-2J}=(-1)^{\frac{m+1}{2}} S_J(m),\qquad
  \rho_{m-2J-1}=(-1)^{\frac{m+1}{2}} T_J(m),\qquad k\ge \tfrac{m+1}{2},
  \label{eq:matching}
\end{equation}
for $m=5,9,13,17,21, \cdots$, e.g.\ for $m=17$ one finds
$T_1=2/15$, $T_2=2/585$, $T_3=4/225225$, reproducing the $\xi^3,\xi^5,\xi^7$
coefficients of $R_{17}$.

We define the reconstruction map on the $D$-tower by
\begin{equation}
\boxed{\;
\big(\Delta^{-1}g\big)(z)\;=\;g(z)\;+\;
\sum_{j=1}^{\lfloor(m-1)/2\rfloor}\frac{\xi^{2j}}{d_j(m)}\,D_{m-2j}(z),
\qquad m=d-2,
\;}
\label{Dinv}
\end{equation}
with $d_j(m)$ as in \eqref{closed}. The operator is of the form
\begin{equation}
\Delta^{-1} = \mathbf{1} + \sum_{j} w_j \widehat{T}_j,
\end{equation}
 with $w_j=1/d_j(m)$ and $\widehat{T}_j$ the ladder-lowering map $D_m(z)\mapsto\xi^{2j}D_{m-2j}(z)$. It returns its
input $g(z)$ together with a weighted sum of $D$-tower elements that
does not depend on $g$. So $\Delta^{-1}$ is defined on the basis by
\begin{equation}
D_m\mapsto D_m+\sum_j\xi^{2j}D_{m-2j}/d_j(m)
\end{equation}
 and the symbol is
shorthand for the inverse of the descent ladder on each rung.  Applied to the $D$-tower it returns the
Ramakrishnan remainder,
\begin{equation}
\Delta^{-1}[D_{d-2}]=R_{d-2},
\label{Rmap}
\end{equation}
with the identities \eqref{Dladd} being the cases $m=5,9,13$.
The two branches collapse to a single closed form where every coefficient
appearing in $R_m$ has magnitude
\begin{equation}
\boxed{
c_{m,n}=2^{n}\,\frac{(q+1)!\,(2q+2-n)!}{n!\,(q+1-n)!\,(2q+2)!},
\qquad q=\tfrac{m-3}{2},\qquad 0\le n\le q+1,
\label{besselcoef}}
\end{equation}
the $n=2J$ and $n=2J+1$ entries reproducing $S_J$ and $T_J$ and we
verify \eqref{besselcoef} against every coefficient of $R_5,\dots,R_{21}$
and the closed forms for $S_J$ and $T_J$ exactly for all $m\le41$ and all
$J$ \footnote{The same coefficient tower follows from the normalized
coefficients of Ref.~\cite{Karydas2025}. Their eq.~(3.22) gives
$a_n^{(L)}=2^{n+1}L(2L-n)!/((L-n)!n!)$ for $d=2L+1$ and the ratio
$a_n^{(L)}/a_0^{(L)}$ equals the closed form \eqref{besselcoef} at $L=q+1=(m-1)/2$.}. 

\smallskip\noindent\textbf{Scope of the checks.} The reconstruction is compared with
the explicit remainders for $d=7,11,15$ and with the recurrence for $19,23$,
\eqref{besselcoef} is checked exactly for all odd $m\le41$ and the roots of
Table~\ref{tab:roots} run through $m=49$ ($d=51$), each obtained by iterating
\eqref{rec}. The numbers $c_{m,n}$ are the coefficients of the reverse Bessel polynomial
$\theta_{q+1}(x)=x^{q+1}y_{q+1}(1/x)$ \cite[18.34.2]{dlmf}, equivalently the
coefficients of $y_{q+1}$ read from the leading degree downward and normalized
by the leading coefficient.
 The support property
\eqref{support} is then simply the degree bound $n\le q+1$ and the sign
structure of $R_m$ is $(-1)^{(m+1)/2}$ on the polylogarithmic part at
every odd rung.

The $m=17,21$ remainders are (arguments $\mathrm{Li}_k\equiv\mathrm{Li}_k(e^{-\xi})$):
\begin{align}
R_{17} &= -\mathrm{Li}_{17} - \xi\,\mathrm{Li}_{16} - \tfrac{7}{15}\xi^2\,\mathrm{Li}_{15}
         - \tfrac{2}{15}\xi^3\,\mathrm{Li}_{14} - \tfrac{1}{39}\xi^4\,\mathrm{Li}_{13}
         - \tfrac{2}{585}\xi^5\,\mathrm{Li}_{12} \notag\\
        &\qquad - \tfrac{2}{6435}\xi^6\,\mathrm{Li}_{11} - \tfrac{4}{225225}\xi^7\,\mathrm{Li}_{10}
         - \tfrac{1}{2027025}\xi^8\,\mathrm{Li}_{9}
         + \frac{\xi^{17}}{139700231921250}\,, \label{eq:R17} \\[2mm]
R_{21} &= -\mathrm{Li}_{21} - \xi\,\mathrm{Li}_{20} - \tfrac{9}{19}\xi^2\,\mathrm{Li}_{19}
         - \tfrac{8}{57}\xi^3\,\mathrm{Li}_{18} - \tfrac{28}{969}\xi^4\,\mathrm{Li}_{17}
         - \tfrac{7}{1615}\xi^5\,\mathrm{Li}_{16} \notag\\
        &\qquad - \tfrac{7}{14535}\xi^6\,\mathrm{Li}_{15} - \tfrac{4}{101745}\xi^7\,\mathrm{Li}_{14}
         - \tfrac{1}{440895}\xi^8\,\mathrm{Li}_{13} - \tfrac{1}{11904165}\xi^9\,\mathrm{Li}_{12}
         - \tfrac{1}{654729075}\xi^{10}\,\mathrm{Li}_{11} \notag\\
        &\qquad + \frac{\xi^{21}}{18004146789314936250}\,. \label{eq:R21}
\end{align}

\subsection{5.3 Identification with the Thermal Free-Energy Hierarchy}

Encouraged by the generation of the remainder functions by the inverse dimensional ladder, we now exhibit an exact identification with the dimensionless thermal
free-energy functions appearing in the single-valued polylogarithmic
representation of Ref.~\cite{SingleVP}.  The added content here is the
closed-form coefficient tower $S_J(m)$, $T_J(m)$ and the recurrence
\eqref{rec}.

Let
\begin{equation}
m=d-2,
\qquad
z=\bar z=e^{-\xi},
\qquad
\xi=\beta\sigma ,
\end{equation}
where $d=4k+3$ and hence $m=4k+1$.  In the notation of
Ref.~\cite{SingleVP}, the dimensionless grand-canonical free-energy
function is written as
\begin{equation}
C_m(z,\bar z)
=
K_m\ln^m|z|
+\frac{\Omega_{m-1}}{(2\pi)^{m-1}}
\left(i_m+\bar i_m\right),
\end{equation}
(here $\Omega_{m-1}\equiv 2\pi^{(m-1)/2}/\Gamma\!\bigl(\tfrac{m-1}{2}\bigr)$ and $K_m$ and $i_m$ are
defined in Sec.~6),
where the second term admits a single-valued polylogarithmic
representation.  On the real thermal slice
$z=\bar z=e^{-\xi}$, this representation takes the form \footnote{On the real slice $z=\bar z=e^{-\xi}$ the single-valued polylogarithm
combination of Ref.~\cite{SingleVP} (their eqs.~(6)--(11) with $d=m$) equals
$C_m^{\citenum{{SingleVP}}}(\xi)=- C_m(\xi)$,
so the identification in \eqref{eq:Cm_general} is a structural one -- same polylogarithmic
tower, normalization fixed by \eqref{eq:cmcoef}, \eqref{eq:Am}, \eqref{eq:Nm}.}
\begin{equation}
C_m(\xi)=\mathcal N_m\sum_{n=0}^{(m-1)/2} c_{m,n}\,\xi^{n}
    \operatorname{Li}_{m-n}(e^{-\xi})-\frac{\xi^{m}}{A_m\,\pi^{(m-1)/2}},
\qquad m=d-2=4\ell+1\ ,
\label{eq:Cm_general}
\end{equation}
\begin{equation}\label{eq:cmcoef}
  c_{m,0}=c_{m,1}=1, \qquad c_{m,2J}=S_J(m), \qquad c_{m,2J+1}=T_J(m)
  \qquad (J\ge 1),
\end{equation}
\begin{equation}\label{eq:Am}
A_m = 2^{\,(m-1)/2}\; m\;(m-2)!!\,,
\qquad m=4\ell+1\quad (m\geq 5)\ ,
\end{equation}
with
\begin{equation}
\mathcal N_m
=
\frac{2^{\,2-m}\Gamma(m)}
{\pi^{(m-1)/2}\Gamma\!\left(\frac{m+1}{2}\right)}.
\label{eq:Nm}
\end{equation}

The coefficient structure in Eq.~\eqref{eq:Cm_general} is precisely
the one generated by the inverse dimensional ladder of the present
construction.  More explicitly (see Fig.~\ref{fig:ladder}), comparison with the remainder
functions obtained above gives
\begin{equation}
\boxed{
R_m(\xi)
=
-\frac{1}{\mathcal N_m}\,
C_m(\xi)
},
\qquad
m=d-2=4\ell+1 .
\label{eq:R_C_general}
\end{equation}
Thus, the inverse ladder does not merely generate polylogarithmic
functions with a similar structure but we observe that its remainder at dimension $d$
is proportional to the dimensionless thermal free-energy function
of the corresponding odd-dimensional theory at dimension $d-2$.

For example, at $m=5$,
\begin{equation}
C_5(\xi)
=
\frac{3}{2\pi^2}
\left[
\operatorname{Li}_5(e^{-\xi})
+\xi\operatorname{Li}_4(e^{-\xi})
+\frac{\xi^2}{3}
\operatorname{Li}_3(e^{-\xi})
\right]
-\frac{\xi^5}{60\pi^2},
\end{equation}
and therefore
\begin{equation}
-\frac{2\pi^2}{3}C_5(\xi)
=
-\operatorname{Li}_5(e^{-\xi})
-\xi\operatorname{Li}_4(e^{-\xi})
-\frac{\xi^2}{3}\operatorname{Li}_3(e^{-\xi})
+\frac{\xi^5}{90}.
\end{equation}
Consequently,
\begin{equation}
R_5(\xi)
=
-\frac{2\pi^2}{3}C_5(\xi)
.
\label{eq:R5_C5}
\end{equation}

The same identification holds at the next nontrivial rung.  For
$m=9$ one finds
\begin{equation}
C_9(\xi)
=
\frac{105}{8\pi^4}
\left[
\operatorname{Li}_9(e^{-\xi})
+\xi\operatorname{Li}_8(e^{-\xi})
+\frac{3\xi^2}{7}\operatorname{Li}_7(e^{-\xi})
\right.
\left.
+\frac{2\xi^3}{21}\operatorname{Li}_6(e^{-\xi})
+\frac{\xi^4}{105}\operatorname{Li}_5(e^{-\xi})
\right]
-\frac{\xi^9}{15120\pi^4},
\end{equation}
which gives
\begin{equation}
-\frac{8\pi^4}{105}C_9(\xi)
=
-\operatorname{Li}_9(e^{-\xi})
-\xi\operatorname{Li}_8(e^{-\xi})
-\frac{3\xi^2}{7}\operatorname{Li}_7(e^{-\xi})
-\frac{2\xi^3}{21}\operatorname{Li}_6(e^{-\xi})
-\frac{\xi^4}{105}\operatorname{Li}_5(e^{-\xi})
+\frac{\xi^9}{198450},
\end{equation}
and hence
\begin{equation}
R_9(\xi)
=
-\frac{8\pi^4}{105}C_9(\xi).
\label{eq:R9_C9}
\end{equation}

Likewise, the $m=13$ rung reproduces the complete remainder
\begin{align}
R_{13}(\xi)
={}&
-\operatorname{Li}_{13}(e^{-\xi})
-\xi\operatorname{Li}_{12}(e^{-\xi})
-\frac{5\xi^2}{11}\operatorname{Li}_{11}(e^{-\xi})
-\frac{4\xi^3}{33}\operatorname{Li}_{10}(e^{-\xi})
\nonumber\\
&-\frac{2\xi^4}{99}\operatorname{Li}_{9}(e^{-\xi})
-\frac{\xi^5}{495}\operatorname{Li}_{8}(e^{-\xi})
-\frac{\xi^6}{10395}\operatorname{Li}_{7}(e^{-\xi})
+\frac{\xi^{13}}{2809456650},
\end{align}
which is again obtained from Eq.~\eqref{eq:Cm_general} by the
normalization in Eq.~\eqref{eq:R_C_general}. In the same way we take:

\begin{equation}
R_{13}(\xi)
=
-\frac{32\pi^6}{10395}C_{13}(\xi).
\label{eq:R13_C13}
\end{equation}
The polynomial term in the remainder is therefore not an additional
unrelated contribution.  It is precisely the image, under the same
normalization, of the explicit $\ln^m|z|$ term in the free-energy
function.  In particular, since
$
\ln|z|=-\xi ,
$
the odd-dimensional polynomial contribution has the required sign
to reproduce the polynomial terms appearing in $R_m$.

The inverse dimensional construction can consequently be summarized
schematically as
\begin{equation}
D_d
\quad\xrightarrow{\;\Delta^{-1}\;}
R_{d-2}
\quad\longleftrightarrow\quad
C_{d-2},
\end{equation}
with the exact relation
\begin{equation}
R_{d-2}(\xi)
=
-\frac{
\pi^{(d-3)/2}
\Gamma\!\left(\frac{d-1}{2}\right)
}{
2^{\,4-d}\Gamma(d-2)
}
C_{d-2}(e^{-\xi},e^{-\xi}).
\label{eq:R_C_dminus2}
\end{equation}

This establishes a direct connection between the inverse dimensional
ladder of the thermal gap equation and the single-valued
polylogarithmic thermal free-energy hierarchy.  The identification is
an algebraic relation between the corresponding dimensionless
thermal functions which does not imply an equivalence between the
underlying Gross--Neveu theory and the theory considered in
Ref.~\cite{SingleVP}.

The functions $C_m$ were constructed in Ref.~\cite{SingleVP} from the
Matsubara representation of the free energy. What is added here is
threefold: the same hierarchy is regenerated by a
dimension-lowering inverse operator. Its coefficients are the closed
forms $S_J(m)$ and $T_J(m)$
and its zero locus serves as a reference organizing principle for the
thermal spectrum. Its physical status is specified in Sec.~5.4.
The content of \eqref{eq:R_C_general} at each rung $m=4\ell+1$ is algebraic (given
\eqref{eq:cmcoef} and the recurrence \eqref{rec} the identity holds
coefficient by coefficient with no additional physical input) which
is precisely why it can be checked in closed form at every rung of the physical tower.

\subsection{5.4 Predictions and physical meaning}

Starting from previous numerical results reported in \cite{Filothodoros2026}, the zero locus of the reconstructed remainders gives the balance points of the
subtracted thermal sector,
\begin{equation}
R_{d-2}(e^{-\xi})=0\;\Rightarrow\;
\xi_7=2.17756,\quad \xi_{11}=3.55044,\quad \xi_{15}=4.93425, \quad \xi_{19} = 6.32077, \quad \xi_{23} = 7.70846,
\label{roots}
\end{equation}
for $d=7,11,15,19,23$ respectively \footnote{The condition $R_{d-2}(e^{-\xi})=0$ is the thermal gap-equation
condition restricted to the subtracted thermal sector and written in the
single-valued basis. Through \eqref{eq:R_C_general} it is equivalent to the
vanishing of the dimensionless sector free-energy functional and within the
sector that vanishing is the balance point of the internal-energy and entropy
contributions, in the sense of Ref.~\cite{Filothodoros2026}. The sector
functional is not the full physical free energy of the model. The inverse ladder constructed here
gives a closed-form route to the same balance points, complementing the
finite-difference analysis of the original gap equation.}
 The consecutive spacings
\begin{equation}
  \xi_{4k+7}-\xi_{4k+3}:\quad 1.3729,\ 1.3838,\ 1.3865,\ 1.3877,\ \ldots
  \label{eq:spacing}
\end{equation}
are monotonically increasing, approaching a constant gap as $d\to\infty$.
The recurrence \eqref{rec} also produces the ladder coefficients for the next
members of the sequence:
\begin{align}
&m=17\ (d=19): \quad
c_j=\frac{1}{30},\frac{1}{1560},\frac{1}{102960},\frac{1}{7413120},
\frac{1}{518918400},\frac{1}{31135104000},\frac{1}{1307674368000},
\frac{1}{20922789888000},\\
&m=21\ (d=23): \quad
c_j=\frac{1}{38},\frac{1}{2584},\frac{1}{232560},\frac{1}{24186240},
\frac{1}{2660486400},\frac{1}{287332531200},\frac{1}{28158588057600}, \nonumber\\
&\frac{1}{2252687044608000},\frac{1}{121645100408832000},
\frac{1}{2432902008176640000}.
\end{align}

\smallskip\noindent\textbf{Status of the zero-locus condition.}
It is worth being precise about what Eq.~\eqref{roots} defines. The
condition $R_{d-2}(e^{-\xi})=0$ is the thermal gap-equation condition
restricted to the subtracted thermal sector, obtained in two controlled
steps: the vacuum part is absorbed into the
renormalized gap as in Ref.~\cite{Filothodoros2026}, which fixes the
reference-scheme normalization $A_m$ of \eqref{eq:Am} and the thermal
equation is projected onto the single-valued basis where it truncates
to the finite balance relation \eqref{appB:balance} (as we will see in Sec.~6). No further
approximation is involved, so the tabulated $\xi_m$ are roots of the
large-$N$ saddle-point equation of the subtracted thermal sector,
restricted to the $(\eta,\alpha)$
sectors specified in Secs.~2 and 5.5. Within these sectors, the balance function of Sec.~6 increases strictly
through the root, so each rung carries exactly one positive root, which the
dense sign scan at $\theta=0$ also reproduces. A stability analysis of the
corresponding full saddle points lies beyond the scope of the present work. The
$\xi_m$ are therefore the thermal-sector balance scales at a
reference renormalization scheme where coupling-dependent corrections to the
full un-subtracted saddle equation are not computed here.

Interestingly, the
reconstructed remainders are the same single-valued structures appearing in thermal
OPE inversion \cite{SingleVP,Stergiou,BarratEtAl2026} and the finite-T bootstrap \cite{ili18, bar25, bbm26}. Those works present remarkable progress in our understanding of thermal CFTs.

\smallskip\noindent\textbf{Physical meaning and relation to thermal one-point functions.}
We are then able to say that the construction developed here is not a reformulation of the thermal
one-point functions of Ref.~\cite{Karydas2025} but it is a separate structure within the same single-valued polylogarithm
family.  The distinction is threefold:
\begin{enumerate}
\item \emph{Physical object.} In Ref.~\cite{Karydas2025} the single-valued
ladder reconstructs thermal one-point functions (operator averages).  Here,
the ladder acts on the remainders $R_{d-2}$ of the gap equation so its
physical output is not an operator average but the sequence of non-trivial thermal-mass roots of the reduced gap equation of the model, \eqref{roots}.
\item \emph{Mathematical input.} The ladder coefficients of
Ref.~\cite{Karydas2025} are fixed by the conformal block expansion of
one-point functions.  The ladder coefficients derived here, \eqref{rec},
are fixed by the kinematic kernel $(E^2-\sigma^2)^{(d-3)/2}$ and the
requirement that the remainders $R_{d-2}$ have vanishing low-order
polylogarithm terms.
\item \emph{Output.} The zero locus of the reconstructed remainders,
$R_{d-2}(e^{-\xi})=0$, gives the non-trivial sector balance points
$\xi_{4k+3}$ of the reference subtraction of Sec.~5.4.
\end{enumerate}
Thus, while both constructions use the same Zagier--Ramakrishnan functions,
they are distinct problems since one reconstructs averages and the other
reconstructs masses.  The closed-form recurrence \eqref{rec} is the operator
$\Delta^{-1}$ on the $D$-tower whose zero locus computes the thermal
spectrum, complementing the one-point reconstruction of
Ref.~\cite{Karydas2025}.

\begin{figure}[t]
\centering
\begin{tikzpicture}[
  font=\scriptsize,
  box/.style={draw, rounded corners=2pt, minimum width=1.5cm,
              minimum height=0.6cm, align=center, inner sep=2pt},
  a/.style={box, draw=teal!70!black, fill=teal!8},
  b/.style={box, draw=green!50!black, fill=green!6},
  c/.style={box, draw=orange!80!black, fill=orange!8},
  flow/.style={-{Latex}, thick},
  cross/.style={-{Latex}, gray!60!black, thick},
  lab/.style={font=\tiny, gray!60!black, midway},
]
\node[font=\scriptsize\bfseries, teal!70!black] at (0.2,3.0) {sector balance (this work)};
\node[a] (k)  at (0.9,2.3)  {$(E^2\!-\!\sigma^2)^n$};
\node[a] (de) at (2.9,2.3)  {$d\to d-2$};
\node[a] (iv) at (4.9,2.3)  {$c_j=1/d_j(m)$};
\node[a] (rm) at (6.9,2.3)  {$R_m(\xi)$};
\node[a] (bz) at (8.9,2.3)  {$\xi_m$};
\node[a] (rl) at (10.9,2.3){$\begin{array}{c}r_\infty,\ a_1\\[-1pt] \scriptstyle W(2e^{-2})\end{array}$};
\draw[flow,teal!70!black] (k)--(de);
\draw[flow,teal!70!black] (de)--(iv);
\draw[flow,teal!70!black] (iv)--(rm);
\draw[flow,teal!70!black] (rm)--(bz);
\draw[flow,teal!70!black] (bz)--(rl);
\node[font=\scriptsize\bfseries, green!50!black] at (0.2,0.9) {one-point functions};
\node[b] (li)  at (1.4,0.2) {ladder integrals};
\node[b] (op)  at (3.6,0.2) {$C_m(\xi)$};
\node[b] (ope) at (5.8,0.2) {thermal OPE data};
\draw[flow,green!50!black] (li)--(op);
\draw[flow,green!50!black] (op)--(ope);
\node[font=\scriptsize\bfseries, orange!80!black] at (7.4,-1.3) {thermal mass};
\node[c] (sn) at (8.1,-2.0) {large-$N$ saddle};
\node[c] (mt) at (10.1,-2.0){$m_{\rm th}$};
\node[c] (as) at (12.1,-2.0){$0.69486\,k+0.0560686$};
\draw[flow,orange!80!black] (sn)--(mt);
\draw[flow,orange!80!black] (as)--(mt);
\draw[cross] (iv.south) to[bend right=12] node[lab,swap]{ratio (3.22) of \cite{Karydas2025}} (li.north);
\draw[cross] (rm.south) to[bend right=12] node[lab,swap]{$R_m=-C_m/N_m$} (op.north);
\draw[cross] (bz.south) to[bend right=10] node[lab]{same roots} (mt.north);
\draw[cross] (rl.south) to[bend right=6]  node[lab]{same line} ([xshift=-6pt]as.north);
\end{tikzpicture}
\caption{One object, three functionals. Each lane computes a different
functional of the same single-valued polylogarithmic combination at
fugacity $\ee^{-\xi}$: the sector-balance zero (top), the thermal
one-point data (middle) and the thermal mass (bottom). Arrows mark
identities verified in the text.}
\label{fig:lanes}
\end{figure}
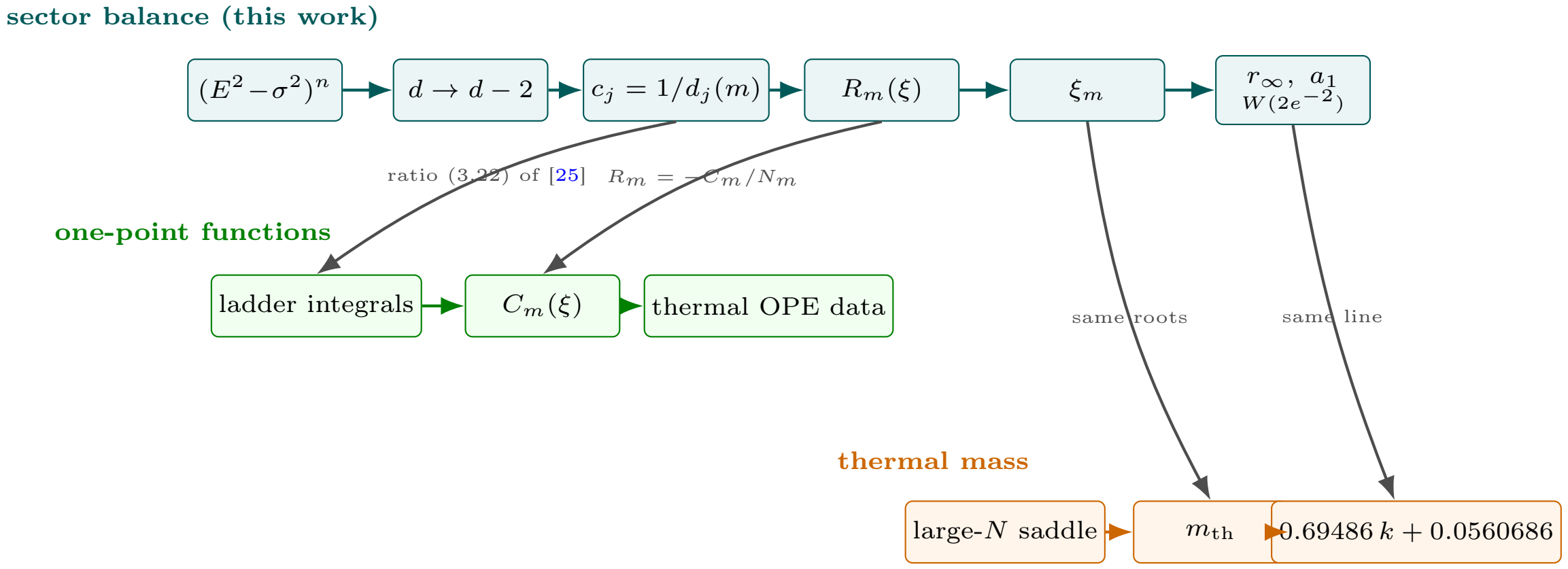

Figure~\ref{fig:lanes} displays this correspondence where the three lanes evaluate
distinct functionals of a common single-valued polylogarithmic combination at
fugacity $\ee^{-\xi}$, namely the sector-balance zero, the thermal one-point
data and the thermal mass.

\subsection{5.5 The Gross--Neveu sector and the thermal half-period}
\label{sec:gn}

For the fermionic Gross--Neveu model the effective fugacity carries the
statistics sign,
\begin{equation}
z_F=-e^{-\xi-i\theta},
\qquad \theta=\beta\alpha,
\end{equation}
whereas for the bosonic $\mathbb{CP}^{N-1}$ model it is
$z_B=+e^{-\xi-i\theta}$. The two theories exchange their alternating and
non-alternating sectors under a shift by one half thermal period,
$\theta\mapsto\theta+\pi$, so that
$z_F(\theta+\pi)=z_B(\theta)$ and
$z_B(\theta+\pi)=z_F(\theta)$. At $\theta=0$ the Gross--Neveu model lies in
the alternating sector and the bosonic model in the non-alternating one,
while at $\theta=\pi$ the assignments are interchanged. The full
$\sigma\neq0$ gap equation on the $d=4\ell+3$ sequence was formulated on
the alternating sector in Ref.~\cite{Filothodoros2026}.

The inverse-ladder coefficients $c_j=1/d_j(m)$ do not involve the
fugacity, so the half-period shift leaves them unchanged. What changes
is the evaluation of the reconstructed remainder. For
$z=+e^{-\xi}$ the remainder $R_m$ has the positive roots of
Sec.~5.4. For the physical rungs $m=4\ell+1$ considered there, replacing
$z=+e^{-\xi}$ by $z=-e^{-\xi}$ makes every polylogarithmic contribution
positive: $\Li_k(-e^{-\xi})<0$ multiplies a negative coefficient, while
the pure $\xi^m$ term is positive. Hence
$R_m(-e^{-\xi})>0$ for all $\xi>0$ and no positive balance root is
selected.

The thermal half-period therefore exchanges the root-bearing and
root-free sectors between the two realizations at the level of the
reconstructed thermal remainder, without modifying the ladder
coefficients or the kinematic reconstruction. The root sequence and
its asymptotic constants belong to the non-alternating sector.

\subsection{5.6 The $\mathbb{CP}^{N-1}$ model}
\label{sec:cp}
Of particular interest is the large-$N$ $\mathbb{CP}^{N-1}$ model, for which
the conditions of the construction hold as well. At large $N$ the constraint bosons are free and
massive at the saddle $i\lambda\to\sigma^{2}$ and the thermal part of the
gap equation is $C_d\!\int_\sigma^{\infty}(E^{2}-\sigma^{2})^{n}
f_{\rm therm}(E)\,dE$ with the Bose occupation, the $T{=}0$ piece absorbed
in $S_{\rm vac}$ \cite[eqs.~(65)--(71)]{Filothodoros2026} \footnote{In the \eqref{kernel} convention this piece is $-I^{(d)}_{\rm therm}$. The
two writings differ by one overall sign and we keep the
normalization of Ref.~\cite{Filothodoros2026} here so that the quoted
$\alpha=0$ value and remainder match it term by term.
}. Two realisations
occur, according to the phase. At $\alpha=0$ the part evaluates to
$-2\ln(1-e^{-\xi})$ where the tower is $\{\Li_k(e^{-\xi})\}$ and the remainder of
the ladder \eqref{Dinv} equals $-R_{d-2}$ identically --- the same
coefficients $c_j=1/d_j$, the same $S_J,T_J$ and the same $\xi^{m}$
normalisations $1/90$, $1/198450$, $1/2809456650$ --- whence the same distinguished mass scales
$\xi_7=2.1775554245$, $\xi_{11}=3.5504419789$, $\xi_{15}=4.9342473311$,
$\xi_{19}=6.3207655948$ and the same constants $r_\infty$, $L$, $a_1$ of
Sec.~6. At the bosonization midpoint we take $-2\ln(1+e^{-\xi})$ and the
alternating tower $\{\Li_k(-e^{-\xi})\}$ is organised by the identical
ladder coefficients, but its remainder is strictly positive in all signs over $\xi>0$ \cite{Filothodoros2026} (each $\Li_k(-e^{-\xi})<0$ multiplies a negative coefficient and
the pure $\xi^m$ term is positive), so no mass is
selected in this case. The zero-locus mechanism of Sec.~5.4 thus requires a Bose-type
(non-alternating) thermal sector. Within that sector the inverse ladder and
its asymptotic constants are model-independent, across fermions and bosons.

\smallskip\noindent\textbf{Rungs outside $m=4\ell+1$.}
The operator \eqref{Dinv} is defined at every odd rung. At the
complementary rungs $m\equiv 3\pmod 4$ ($d=5,9,13,\dots$) the ladder
still closes with the support property \eqref{support} so what changes is
the sign structure. At these rungs the polylogarithmic part enters with
the sign $(-1)^{(m+1)/2}$, which is positive on this congruence class,
and the pure $\xi^m$ term is positive as well, so every term shares one
sign for e.g.
\begin{equation} 
R_7=\Li_7+\xi\Li_6+\tfrac25\xi^2\Li_5+\tfrac1{15}\xi^3\Li_4+\xi^7/3150>0
\end{equation}
and the remainder is strictly positive on the sampled range
$\xi\in(0,12]$. Similarly, the mass condition of Sec.~5.4 therefore selects no
distinguished root at these rungs, in the
same manner as the alternating sector of Sec.~5.6.
This is consistent with our previous work in
\cite{Filothodoros2026}, where the full $\sigma\neq0$ gap equation
is formulated on the $d=4k+3$ sequence, while the
$d\equiv1\pmod4$ dimensions are associated with the even-point
stencil kinematics. It is also compatible with the large-$d$ analysis of Ref.~\cite{davidkumar}, where the
$d\equiv1\pmod4$ sequence is again solved for its thermal masses through a
separate large-$k$ expansion, while the ratio of critical thermal one-point functions to their Gaussian values is exponentially suppressed in $k$.

\smallskip\noindent\textbf{Scope of the results across odd dimensions.}
The kernel-side results (descent \eqref{deriv},
reconstruction $G_d$ and universality on all moments
\eqref{moments}) hold at every odd $d\ge3$, subject
to the integrability conditions of Sec.~4. The $D$-tower
reconstruction $\Delta^{-1}$, the closed forms
\eqref{besselcoef} and the associated support and matching
identities hold at every odd rung $m$. The physical
identification $R_m=-C_m/\mathcal N_m$ and the associated
distinguished thermal-root condition are established on the
$m=4\ell+1$ subtower. The twisted extension of Sec.~6.1
provides a further continuation of the reconstruction to
non-zero fugacity twist, with the corresponding root
structure analysed separately.

\section{6. Closed form of the asymptotic root spacing}\label{appB}

At criticality the gap equation reduces to $R_{d-2}(e^{-\xi})=0$, whose positive roots $\xi_m$ ($m\equiv d-2=4\ell+1$) are the sector balance points $\xi=\beta\sigma$ of the reference subtraction of
Sec.~5.4. Expanding the logarithmic thermal factor term by term and reducing each term to incomplete gamma functions, the same equation can be written in the equivalent integral form
\begin{equation}
K_m\,\xi^m=\frac{\Omega_{m-1}}{(2\pi)^{m-1}}\,2\,i_m(\xi),
\qquad
\Omega_m\equiv\frac{2\pi^{m/2}}{\Gamma(m/2)},
\qquad
K_m\equiv\frac{\pi \Omega_m}{m\,(2\pi)^m},
\label{appB:balance}
\end{equation}
where $|\sin(\pi m/2)|=1$ for odd $m$ and
\begin{equation}
i_m(\xi)=\int_\xi^\infty dt\; t\,(t^2-\xi^2)^q\,\ln\frac{1}{1-e^{-t}},
\qquad q\equiv\frac{m-3}{2}.
\label{appB:im}
\end{equation}
We use the integral form because it exposes the large-$q$ structure. As before, we clearly see in Table~\ref{tab:roots} that the spacings increase monotonically and approach an apparently finite limiting value.

\smallskip\noindent\textbf{Uniqueness of the root.}
For odd $m\geq5$, the left-hand side of
Eq.~\eqref{appB:balance}, $K_m\xi^m$, increases strictly
from zero, whereas the right-hand side
\begin{equation}
\mathcal{I}_m(\xi)\equiv
2\Omega_{m-1}i_m(\xi)/(2\pi)^{m-1}
\end{equation}
decreases strictly.
Indeed, differentiating Eq.~\eqref{appB:im} with respect
to $\xi$, the boundary term vanishes for $q\geq1$ and
\begin{equation}
i_m'(\xi)=
-2q\xi\int_\xi^\infty
t(t^2-\xi^2)^{q-1}
\ln\frac{1}{1-e^{-t}}\,dt<0.
\end{equation}
Moreover, $\mathcal{I}_m(0^+)>0$ and
$\mathcal{I}_m(\infty)=0$. Hence
$K_m\xi^m-\mathcal{I}_m(\xi)$ increases strictly
from $-\mathcal{I}_m(0^+)<0$ to $+\infty$ and
vanishes exactly once. The positive root of
Eq.~\eqref{appB:balance} is therefore unique for every
odd $m\geq5$ and in particular on every physical rung
$m=4\ell+1$. (The integral balance equation retains this unique root also
off the physical rungs for e.g. $\xi=2.8612$ at $m=7$. Its
equivalence with the ladder condition $R_m=0$ holds on $m=4\ell+1$, where
$R_m$ is the balance function itself.)

It is worth making the status of the balance reading precise. For a fixed
odd rung $m\ge5$, define the dimensionless sector free-energy functional
$F_m^{\rm sec}(\beta,\sigma)\equiv \kappa_m\,T^{m}\,R_m(e^{-\beta\sigma})$
($\kappa_m>0$), with $U_m^{\rm sec}\equiv\partial(\beta F_m^{\rm sec})/\partial\beta$
and $S_m^{\rm sec}\equiv-\partial F_m^{\rm sec}/\partial T$, at fixed $\sigma$. Then the Euler
identity $F_m^{\rm sec}=U_m^{\rm sec}-T\,S_m^{\rm sec}$ holds identically for
any $R_m$, the critical root condition $R_m(e^{-x_m})=0$ is equivalent to
$U_m^{\rm sec}=T\,S_m^{\rm sec}$ and $x_m$ is unique on each rung
$m=4\ell+1$ by the monotonicity of the balance function. Within the sector,
therefore, the balance reading is an exact consequence of the remainder-zero condition and it should be understood as a thermodynamic parametrization of the balance point. So it is an identity where
the gap root $x_m$ is the point where the sector free-energy functional has a
single zero and its energy and entropy contributions are equal.

The same reading fixes the relation between the two representations. In view of the
boxed identity \eqref{eq:R_C_general}, on the $m=4\ell+1$ subtower the difference of the
two sides of Eq.~\eqref{appB:balance} is the remainder itself,
\begin{equation}
K_m\xi^m-\mathcal{I}_m(\xi)
=\mathcal{N}_m R_m(\xi)
=-C_m(\xi),
\qquad m=4\ell+1,
\label{appB:ident}
\end{equation}
so the two forms differ only by the positive rung-dependent constant
$\mathcal{N}_m$ of Eq.~\eqref{eq:Nm}, and the root condition is equivalently the
vanishing of the dimensionless grand-canonical free-energy function of the $d-2$
theory of Ref.~\cite{SingleVP}, a thermal-mass condition of the type used to locate
critical points of thermal two-point functions \cite{LiPetkou2026}.
The monotonicity argument displayed above applies to every odd $m\ge5$, while this
identification uses the physical normalization and is therefore stated on the
$m=4\ell+1$ subtower. Nothing is imposed on the model at the crossing: the increasing
side is the pure $\xi^m$ term and the decreasing side is the thermal
integral, and they meet once.

\smallskip\noindent\textbf{Where the physical input enters.}
The reduction from the model to Eq.~\eqref{appB:balance} uses one convention only:
the vacuum part of the thermal gap integral is absorbed into the renormalized gap
parameter as in Ref.~\cite{Filothodoros2026}, and the thermal remainder is the
sector integral $\Iop^{\,n}[f_{\rm therm}]$ of Eq.~\eqref{Iop2}. With that convention
the identity \eqref{appB:ident} makes the three root conditions identical,
\begin{equation}
R_m(e^{-\xi})=0
\;\Longleftrightarrow\;
C_m(\xi)=0
\;\Longleftrightarrow\;
K_m\xi^m=\mathcal I_m(\xi),
\qquad m=4\ell+1,
\label{eq:rootchain}
\end{equation}
and no further dynamical input is used. Coupling-dependent corrections to the
un-subtracted saddle-point equation are not computed here, so the roots
\eqref{roots} are stated as roots of the subtracted sector equation.

\begin{table}[ht]
\centering
\begin{tabular}{c c c c}
\hline
$d$ & $m$ & $\xi_m$ & $\Delta\xi_m\equiv\xi_{m}-\xi_{m-4}$\\
\hline
7  & 5  & 2.1775554245 & ---\\
11 & 9  & 3.5504419789 & 1.3728865543\\
15 & 13 & 4.9342473311 & 1.3838053522\\
19 & 17 & 6.3207655948 & 1.3865182637\\
23 & 21 & 7.7084635931 & 1.3876979983\\
27 & 25 & 9.0967904455 & 1.3883268524\\
31 & 29 & 10.4854924163 & 1.3887019708\\
35 & 33 & 11.8744360351 & 1.3889436187\\
39 & 37 & 13.2635444051 & 1.3891083700\\
43 & 41 & 14.6527701128 & 1.3892257077\\
47 & 45 & 16.0420823386 & 1.3893122258\\
51 & 49 & 17.4314601837 & 1.3893778451\\
\hline
\end{tabular}
\caption{Sector balance points $\xi_m$ and consecutive spacings for the sequence $d=4k+3$.}
\label{tab:roots}
\end{table}

To analyze the saturation, set $\xi=rq$ with $q\to\infty$. The dominant contribution to $i_m$ comes from the $n=1$ term of the logarithmic thermal expansion,
\begin{equation}
i_m\simeq\frac12\int_0^\infty ds\; s^q e^{-\sqrt{s+\xi^2}},
\end{equation}
the neglected terms being exponentially suppressed. Steepest descent, with saddle point $s_*=2q^2w$ and $w\equiv1+\sqrt{1+r^2}$, gives (see Appendix A.3)
\begin{equation}
i_m\simeq \sqrt{2\pi}\; w^{3/2}(w-1)^{-1/2}\, q^{2q+3/2}\, e^{q[\ln(2w)-w]},
\label{appB:sd}
\end{equation}
while Stirling's formula for $\Gamma(m/2)$ and $\Gamma((m-1)/2)$ reduces the prefactors of Eq.~(\ref{appB:balance}). Substituting both into the balance equation and expanding in powers of $1/q$, the coefficient of $q$ must vanish:
\begin{equation}
A(r)\equiv \sqrt{1+r^2}+\ln\frac{r^2}{2\left(\sqrt{1+r^2}+1\right)}+1=0.
\label{appB:A}
\end{equation}
More intriguingly, we seem to be able to give this in one line by writing $c\equiv\sqrt{1+r^2}$, so Eq.~(\ref{appB:A}) is equivalent to 
\begin{equation}
(c-1)e^{c-1}=2e^{-2},
\end{equation}
hence 
\begin{equation}
c-1=W(2e^{-2}),
\end{equation}
 with $W$ the principal branch of the Lambert $W$ function  \cite{Cor96}. Therefore
\begin{equation}
r_\infty=\sqrt{W(2e^{-2})\left(2+W(2e^{-2})\right)}
=0.69485975476278747647\ldots,
\label{appB:rinf}
\end{equation}
and since consecutive roots differ by $\Delta q=2$,
\begin{equation}
\boxed{
L\equiv\lim_{m\to\infty}\left(\xi_{m}-\xi_{m-4}\right)=2r_\infty
=2\sqrt{\left(1+W(2e^{-2})\right)^2-1}
=1.38971950952557495294675274266\ldots.
\label{appB:L}}
\end{equation}
Carrying the expansion one order further fixes the next-to-leading constant, 
\begin{equation}
\xi=r_\infty q+a_1+O(1/q)
\end{equation}
with $a_1=1.4457881370.$\footnote{The roots of Eq.~\eqref{appB:balance} can also be obtained
independently from a Bessel-$K$ representation of
$i_m$ via $t=\xi\cosh u$, which confirms the constants above.}

Evidence comes from Refs.~\cite{davidkumar, dk26} where they analyzed the same sequence of roots in the large-$d$ limit (cf. \cite{dk23} for large-d thermal one-point functions and \cite{dk25b} for $S_1\times S_2$) using the ansatz 
\begin{equation}
m_{\rm th}=\alpha k+\beta\log k+c 
\end{equation}
with $k=(d-1)/2$. The vanishing of the coefficient of $k$ in their exponent yields the transcendental equation 
\begin{equation}
\log\left[2\left(\sqrt{\alpha^2+1}+1\right)\right]-\sqrt{\alpha^2+1}-2\log\alpha-1=0,
\end{equation}
 (Eq.~(2.97) of that work), which is algebraically identical to Eq.~(\ref{appB:A}). Its solution $\alpha=r_\infty$ is quoted there to five digits as $0.69486$, leading to
\begin{equation} 
 m_{\rm th}=0.69486\,k+0.0560686
\end{equation} 
 (Eq.~(2.98) of that work). The present analysis identifies the constants underlying that asymptotic formula: $2r_\infty=1.3897195095\ldots$ is the limiting spacing between consecutive roots, while the next-to-leading constant $a_1-2r_\infty=0.0560686275\ldots$ reproduces the quoted $0.0560686$. Since the balance equation depends on the model only through the kinematic kernel and the measure reduction, the same constant governs the corresponding bosonic $CP^{N-1}$ and $O(N)$ \cite{dk26} sequences as well, which eventually might organize better our understanding
of the thermal spectra across statistics. This fits rather nicely with the statistics-independence of the kinematic kernel.

A closed-form use of the Lambert $W$ function for thermal scales of ideal
$d$-dimensional Bose gases predates this analysis \cite{tanguay10}, there the $W$
function inverts a logarithmic thermal relation rather than the balance condition of
a large-$N$ gap equation.

\subsection{6.1 The twisted tower.}
\label{sec:twist}

\begin{figure}[t]
\centering
\includegraphics[width=0.7\columnwidth]{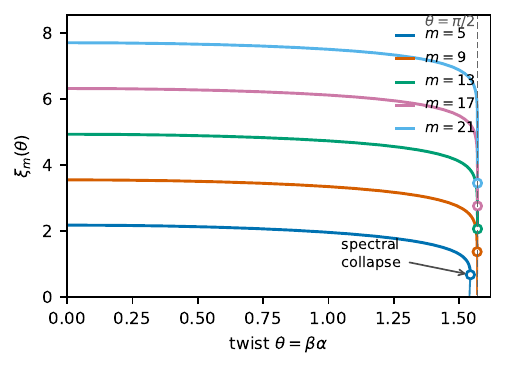}
\caption{Twisted distinguished masses $\xi_m(\theta)$ for $m=5,\ldots,21$.
Thin segments near the line: partner branches born at $\xi=0$. Open
circles: saddle-node collapse points $(\theta_m^{*},\xi_m^{*})$. Dotted:
fitted square-root branches. Dashed: limiting twist $\pi/2$.}
\label{fig:twist}
\end{figure}

Because the descent is kinematic and independent of the twist $\alpha$
(footnote to Eq.~\eqref{eq:gen_kernel}), the remainders extend verbatim
to a twisted fugacity (including angles outside the class $\mathbb{X}$
of Sec.~4, since for odd $m$ all ladder coefficients are real and the
identities continue by continuity) through
\begin{equation}
\mathrm{Li}_k(e^{-\xi})\to\mathrm{Re}\,\mathrm{Li}_k(e^{\mathrm{i}\theta-\xi}),\qquad
\theta\equiv\beta\alpha,
\end{equation} 
which at $\theta=0$ reproduces the sector balance points of
Table~\ref{tab:roots}. The dependence on $\theta$ unfolds in three stages,
Fig.~\ref{fig:twist}. First, the distinguished root $\xi_m(\theta)$
simply decreases monotonically. Then a partner solution is born at
$\xi=0$, precisely when $\mathrm{Re}\,\mathrm{Li}_m(e^{\mathrm{i}\theta})=0$
($\theta_b=1.5401,\,1.5688,\ldots$ for $m=5,9,\ldots$). This is a
genuinely separate event of the root geometry (a vanishing of the
leading polylogarithm at $\xi=0$) from the one that follows.
Finally, the pair annihilates at a double zero of the twisted
remainder, at
\begin{equation}
\theta_m^{*}=1.5436090859,\,1.5693405623,\,1.5707192840,\,1.5707922560,\,1.5707961118
\end{equation}
and
\begin{equation}
\xi_m^{*}=0.6721599493,\,1.3696061133,\,2.0629531937,\,2.7568530538,\,3.4511167142
\end{equation}
for $m=5,9,13,17,21$, at which $R_m=\partial_\xi R_m=0$. Since
$\partial_\xi^2R_m$ and $\partial_\theta R_m$ are both non-zero, the
annihilation is a genuine saddle-node and both branches therefore obey
\begin{equation}
\xi=\xi_m^{*}\pm \mathcal{B}_m(\theta_m^{*}-\theta)^{1/2}+\cdots,
\end{equation}
 with $+$ for
the distinguished and $-$ for the partner branch. The squared $m=5$ branch gap behaves as
$(\xi_{+}-\xi_{-})^{2}=4\mathcal{B}_5^{2}(\theta_5^{*}-\theta)\bigl[1+O(\theta_5^{*}-\theta)\bigr]$,
i.e.\ a square-root collapse of the gap itself, in agreement with the
expansion above, with $\mathcal{B}_5^{2}=2\partial_\theta R_5/\partial_\xi^{2}R_5=27.90$. However, we find it remarkable that no positive root
remains beyond $\theta_m^{*}$: the remainder is positive on $(0,15)$ by per-subinterval
minimization and is bounded below by a positive polynomial tail for
$\xi>15$, since the polylogarithms decay as $e^{-\xi}$ and the leading
polynomial term dominates. Both the birth and the collapse angles approach the
even-harmonic limit $\pi/2$, where
\begin{equation}
\mathrm{Re}\,\mathrm{Li}_k(e^{\mathrm{i}\pi/2-\xi})=2^{-k}\,\mathrm{Li}_k(-e^{-2\xi})
\end{equation}
which is the duplication formula \cite{dlmf}
$\Li_k(z)+\Li_k(-z)=2^{1-k}\Li_k(z^2)$ evaluated at
$z=i\,e^{-\xi}$ and
identifies the limiting sector. The two ratio families behave differently since the birth ratios approach $16$
through the geometric error law derived in Appendix~A.4
(computed values $15.73037$, $15.97370$, $15.99821$, $15.99989$), whereas the
collapse ratios $18.67558$, $18.89552$, $18.92580$, $18.93567$ for
$m=5,9,13,17$ increase monotonically and exceed $18.94$ by $m=21$. A two-term
large-rung fit of the collapse deficits locates their limit in the range
$18.950$--$18.955$, for which no closed-form value is available in this work.
 The collapse masses follow the same constant with a
$\Delta m=4$ step,
$\xi_{m}^{*}-\xi_{m-4}^{*}\to r_\infty$ of Eq.~\eqref{appB:rinf}, that is one half of
the $\theta=0$ limiting spacing $L=2r_\infty$ of Eq.~\eqref{appB:L}.
A physical interpretation of the spectral emptiness beyond
$\theta_m^{*}$ would require the full phase structure of the models at
imaginary chemical potential in the sense of \cite{rw86,azm24}, or a
spectral-duality reconstruction of a thermal spectrum from a dual correlator
\cite{GrozdanovVrbica2026}. We
defer it to future work and record here the critical data and their
relation to the analytically determined asymptotic spacing.

\subsection{6.2 Local stiffness of the sector balance points}

Let
\begin{equation}
\Phi_m(\xi)\equiv K_m\xi^{m}-\mathcal I_m(\xi),
\qquad
G_m(\sigma,T)\equiv \kappa_m\,T^{m-1}\,\Phi_m(\beta\sigma),
\end{equation}
with $K_m$ and $\mathcal I_m$ as in \eqref{appB:balance}, and let $W_m$ and
$V_{\rm eff}^{\rm sec}$ be obtained by quadrature, 
\begin{equation}
W_m'=\Phi_m
\end{equation}
and
\begin{equation}
\partial_\sigma V_{\rm eff}^{\rm sec}=G_m.
\end{equation}
These two relations define
$V_{\rm eff}^{\rm sec}$ up to an additive and a linear term in $\sigma$, so that
\begin{equation}
V_{\rm eff}^{\rm sec\prime\prime}(\sigma_m)
=\kappa_m\,T^{m-2}\,\Phi_m'(\xi_m),
\qquad
\xi_m\equiv\beta\sigma_m .
\end{equation}
Differentiating the balance function in closed form gives, for
$q=(m-3)/2\ge1$,
\begin{equation}
\Phi_m'(\xi)
=mK_m\xi^{m-1}
+\frac{4q\,\Omega_{m-1}}{(2\pi)^{m-1}}\,\xi
\int_\xi^\infty t(t^2-\xi^2)^{q-1}
\ln\frac{1}{1-e^{-t}}\,dt>0 ,
\label{eq:stiff}
\end{equation}
where both terms are separately positive for $\xi>0$, so the slope is
positive on every rung. Equivalently, 
\begin{equation}
\Phi_m'(\xi)=\mathcal N_mR_m'(\xi)
\end{equation}
by the identity \eqref{appB:ident}. Each value follows from this analytic
derivative at the tabulated root $x_m$, with the quadrature carried out
through the mode sum \eqref{app:num:Jn} and the explicit tail bound
\eqref{app:num:tail} (see Appendix A.4). The slope relative to the pure-power term,
$\Phi_m'(x_m)/(mK_m x_m^{m-1})$, is
$1.21448,\,1.16009,\,1.14270,\,1.13410,\,1.12897$ for
$m=5,9,13,17,21$, decreasing toward one. At large rung the balance slope is
asymptotically the slope of the pure-power term. Since $\Phi_m(x_m)=0$
identically at the root, this is the Jacobian of the balance condition at a
sector balance point, at zero spatial momentum. A stability analysis of the
full saddle, or of the $p\neq0$ channel, would require the $\sigma^2$
polarization function and is not computed here.

\section{7. Algebraic structure of the dimensional ladder--a structural remark} The ladder identities of Secs.~4--5 suggest studying the dimensional hierarchy as a system of maps acting on the dimension index. If we introduce the basis $|n\rangle$, with $n=(d-3)/2$, so that $d=3,5,7,\ldots$ corresponds to $n=0,1,2,\ldots$ we may define the descent and dilation maps by 
\begin{equation} s|n\rangle=|n-1\rangle,\qquad t|n\rangle=|2n\rangle, \label{eq:ladder-operators} 
\end{equation} 
where the descent is applied only when $n\geq1$. The dilation corresponds to $d\mapsto2d-3$ and doubles the exponent of the thermal kernel. On the domain $n\geq1$, the maps satisfy 
\begin{equation} 
ts|n\rangle=s^2t|n\rangle=|2n-2\rangle. \label{eq:bs-relation} 
\end{equation} 
This is a dilation--descent relation reminiscent of the defining relation of the Baumslag--Solitar group $BS(1,2)$. Since the maps on the physical index tower are not both invertible, however, Eq.~\eqref{eq:bs-relation} does not by itself define a group representation \footnote{The obstruction to a group representation on the physical
index set $\mathbb{N}_0$ is the non-invertibility of the descent and
dilation maps. On the dilation-closed set
$\mathbb{Z}[\tfrac12]$, however, the same maps,
$s(n)=n-1$ and $t(n)=2n$ are invertible and satisfy
$tst^{-1}=s^2$. They therefore generate the standard
permutation representation of $BS(1,2)$ on
$\ell^2(\mathbb{Z}[\tfrac12])$. The physical tower
$\mathbb{N}_0$ is embedded as a distinguished subset of this larger
index space, on which the dilation acts internally, while the descent
is naturally a partial map terminating at the boundary index $n=0$.}. The dilation has a unique fixed index, $n=0$, corresponding to $d=3$. This is also the base of the dimensional descent, where the kernel exponent vanishes and the descent terminates. Thus, the index maps organize the kinematic hierarchy
without defining an exact group symmetry on the physical
tower. Their physical relevance is reflected in the
asymptotic scaling of the distinguished sector balance points, as examined below.

It is natural to ask whether the index maps induce a corresponding transformation of the critical thermal-mass spectrum. For the tabulated roots (here and below the subscript denotes the dimension $d$ cf. Table~\ref{tab:roots}), the dilation-related ratios approach two from below, consistently with the asymptotically linear growth of the critical roots, although no exact multiplicative law holds at finite dimension:
$\xi_{11}/\xi_7=1.63047,\quad \xi_{19}/\xi_{11}=1.78028,\quad
\xi_{35}/\xi_{19}=1.87864,\quad \xi_{51}/\xi_{27}=1.91622$,
with the large-$m$ expansion giving
$\xi_{67}/\xi_{35}\simeq1.936$ and $\xi_{131}/\xi_{67}\simeq1.967$.
We stress that the approach to two is itself a consequence of the
asymptotic arithmetic structure \eqref{appB:L}, so the spectral content lies
in the rate. The doubling defect obeys
\begin{equation}
2\xi_d-\xi_{2d-3}=a_1-r_\infty+O(1/q)\to0.750928\ldots,
\end{equation}
the combination of the constants of Sec.~6, with the measured values decreasing as $0.8047, 0.7801,0.7671,0.7621$. Accordingly, the dilation possesses an asymptotic spectral counterpart organized
by the large-$m$ expansion. This is rather tantalizing. Whether it lifts to an exact transformation
acting on the individual roots remains open.

\section{8. Discussion}

We think that our results offer a new window into the thermal sector of large-$N$ vector models. We have promoted the elementary ladder $d\to d-2$ of the large-$N$ thermal gap
equation to an operatorial dimensional-descent structure and constructed its
inverse on the image of the descent. Beyond the differential inverse
\eqref{deriv} and its continuum Green's-function realization \eqref{Gdef}, our calculations have unveiled the closed-form recurrence \eqref{rec} for the coefficients
of the single-valued polylogarithm ladder, thereby obtaining a fully explicit,
predictive reconstruction operator $\Delta^{-1}$ on the $D$-tower (defined at
every odd rung, selecting distinguished thermal-sector roots on $d=4k+3$).

The main message of our work is that the mechanism is purely kinematic since it is carried over to the
bosonic and fermionic theories and to higher moments of the thermal distribution. Within this scope, the balance reading acquires the status of a sector-internal
definition where the identity $F_m^{\rm sec}=U_m^{\rm sec}-T\,S_m^{\rm sec}$ converts the
root condition into $U_m^{\rm sec}=T\,S_m^{\rm sec}$.
 Moreover, the closed-form spacing of
Sec.~6 shows that the saturation of the distinguished roots is a
universal large-$m$ saddle-point property, fixed by the single
$n{=}1$ Fermi image alone and independent of statistics, hence
expected to organize the bosonic $O(N)$ and $\mathbb{CP}^{N-1}$
sequences identically and it furnishes the first term of a
systematic $1/q$ expansion about $r_\infty$ whose higher orders are now directly testable against exact roots. The $\mathbb{CP}^{N-1}$ realisation of Section~5.6 shows that this is a
property of the kinematic class of large-$N$ vector models. The same construction applies verbatim to a twisted fugacity. Sec.~6.1 reports what it reveals there.

Within the same single-valued family the coefficient tower $c_j=1/d_j(m)$ coincides
with the normalized coefficients of Ref.~\cite{Karydas2025} and is a reverse-Bessel
sequence \cite[18.34.2]{dlmf}. The results not contained in either work are the
closed-form limiting spacing and subleading constant of Sec.~6 obtained through the
Lambert $W$ function and the twisted saddle-node data of Sec.~6.1.

Encouraged by these results, we expect a connection to the thermal inversion
kernels. The identification of the full Green's function $G_d$ with these
kernels remains an important direction for further study. Three further
directions could be very interesting. Firstly, the $1/q$ expansion about
$r_\infty$, whose leading constant $a_1$ is already available, can be
carried to higher orders and confronted with the exact roots at large
$m$, turning the asymptotic spacing into a controlled series. Secondly,
the twist analysis covered $\theta\in[0,\pi/2)$ if we continue it around
the full $\theta$-circle, would place the beginning and collapse angles in
their natural periodic setting and connect them to the phase structure
of theories at imaginary chemical potential,
including the meaning of the spectral emptiness beyond $\theta_m^{*}$.
Third, because the ladder coefficients are known in closed form for
every odd dimension, it is natural to ask whether the same inverse
operator reappears in other kinematic settings where the descent is
expected but not yet exploited --- compactified spatial circles, finite
volume, or the higher-derivative uplifts of thermal correlators. In these settings the momentum measure and
the spectral structure are modified, so the existence of
an inverse ladder would have to be established independently.

\section{Appendix: Analytic derivation of the ladder denominators $d_j$}
\label{Append}

(This appendix follows the notation: $z=e^{-\xi}$,
$\xi=-\ln|z|=\beta\sigma>0$ at the bosonization midpoint and $R_m$ denotes
$R_{d-2}$ with $m=d-2$.)

\subsection{A.1  The ladder and the triangular system.}
\label{App1}
If we begin from:
\begin{equation}
R_m(z)=D_m(z)+\sum_{j=1}^{\lfloor m/2\rfloor}\frac{\xi^{2j}}{d_j}\,D_{m-2j}(z),
\label{eq:ladder}
\end{equation}
the $R_m$ of \eqref{eq:Rm} contain no low-order polylogarithm (\eqref{support}):
writing $K=\frac{m+1}{2}$,
\begin{equation}
R_m=\sum_{k=K}^{m}r_{m,k}\,\xi^{m-k}\Li_k(z)+(\text{pure-}\xi^m\text{ term}),\qquad
r_{m,k}=0\ \text{for }k<K .
\label{eq:support}
\end{equation}
Substituting \eqref{Ddef} into \eqref{eq:ladder}, one verifies that the combination has the
same coefficients $r_{m,k}$ for $m=5,9,13$. Hence the ladder equals $R_m$.
In the general ansatz $F_m=D_m+\sum_j c_j\,\xi^{2j}D_{m-2j}$, requiring support \eqref{eq:support} and separating the two parity classes
$k=m-2J$ and $k=m-2J-1$ yields the vanishing and matching conditions
\eqref{eq:vanishing}--\eqref{eq:matching} below, with the closed forms
\eqref{eq:SJ} and \eqref{eq:TJ}.

The first coefficient is fixed by the equation at $k=m-2$,
\begin{equation}
\frac{(-1)^{(m+1)/2}}{2!}c_0
+(-1)^{(m-1)/2}c_1
=\rho_{m-2},
\end{equation}
where $\rho_{m-2}$ denotes the coefficient of $\Li_{m-2}$ in $R_m$.
From the explicit remainders \eqref{eq:Rm} one finds
\begin{equation}
\rho_{m-2}=-\frac{m-3}{2m-4},
\qquad
m=5,9,13,
\end{equation}
which gives, with $c_0=1$,
\begin{equation}
c_1=\frac{1}{2m-4}.
\label{c1}
\end{equation}
The $r=J$ term is the only one containing $c_J$, hence, once $c_1$ is fixed
by \eqref{c1}, the system following is triangular.
By \eqref{Ddef}, $\xi^{2j}D_{m-2j}$ contains
$\Li_k$ only with $k\le m-2j$ and for fixed $k$ the power of $\xi$ is
$\xi^{m-k}$, independent of $j$. Equivalently, the $\Li_{m-2j-2}$ term of
$\xi^{2j}D_{m-2j}$ carries $\xi^{2j+2}$. For $k=m-2$ the bound
$k\le m-2j$ leaves $j\in\{0,1\}$, so the $\xi^{2}\Li_{m-2}$ equation
receives contributions from $j=0,1$ only and the relation above is
$m$-generic.
This is also the universal coefficient $c_{m,2}$ of the general free-energy
expansion \eqref{eq:cmcoef}, read from the closed-form Matsubara
construction of Ref.~\cite{SingleVP} without reference to the ladder
and it is reproduced by the explicit remainders through $m=21$. 
Requiring support \eqref{eq:support} ($\Li_k$-coefficients vanish only for $k<K$)
and separating the two parity classes $k=m-2J$ and $k=m-2J-1$, one obtains for
$m=4\ell+1$, with $K=(m+1)/2=2\ell+1$:
\begin{align}
    S_J(m)=0 \ \ (\ell+1\le J\le 2\ell), \qquad
  T_J(m)=0 \ \ (\ell\le J\le 2\ell-1),
 \label{app:van}\\
  \rho_{m-2J}=(-1)^{\frac{m+1}{2}}S_J(m) \ \ (J\le \ell), \qquad 
  \rho_{m-2J-1}=(-1)^{\frac{m+1}{2}}T_J(m) \ \ (J\le \ell-1), \label{app:match}
\end{align}
where $S_J(m),T_J(m)$ are the closed forms \eqref{eq:SJ} and \eqref{eq:TJ}, and $\rho_{m,k}$ the coefficients of the explicit remainders \eqref{eq:Rm}.
In either parity the term $r=J$ is the first one containing $c_J$ hence, once $c_1$ is
fixed by \eqref{c1}, the system (\ref{app:van})--(\ref{app:match}) is triangular
and determines all remaining $c_j$ sequentially. The even-index tower
alone is already sufficient: the $J$-th even-index equation is the first
containing $c_J$, so the coefficients follow one by one, and the ratio of
consecutive values reduces to
\begin{equation}
\frac{c_{j+1}}{c_j}
=
\frac{1}{2(j+1)(m-2-2j)},
\end{equation}
and hence we take \eqref{rec}
\begin{equation}
d_1(m)=2m-4,\qquad
d_{j+1}(m)=2(j+1)(m-2-2j)d_j(m).
\end{equation}
Thus the coefficients are fixed recursively by the
polylogarithmic support constraints.  The closed form
\begin{equation}
d_j(m)=2^j j!\prod_{t=0}^{j-1}(m-2-2t)
\end{equation}
then follows immediately by iteration.

\subsection{A.2  Closure for all $J$.}
For $c_j=1/d_j$, the $\Li_{m-2J}$-coefficient is, by \eqref{Ddef} and the
triangular structure,
\begin{equation}
\mathrm{coef}_{\Li_{m-2J}}[F_m]\;=\;(-1)^{\frac{m+1}{2}}\,\xi^{2J}\,
\sum_{r=0}^{J}\frac{(-1)^{r}\,c_r}{(2J-2r)!}\,.
\label{eq:coef}
\end{equation}
With $c_j=1/d_j$ ($d_j$ as in \eqref{closed}), the sum is evaluated in closed
form for general $m$ (\eqref{eq:SJ}):
\begin{equation}
\sum_{r=0}^{J}\frac{(-1)^{r}}{(2J-2r)!}\,\frac{1}{d_r}
\;=\;\frac{\prod_{r=0}^{J-1}\bigl(m-2J-1-2r\bigr)}
{(2J)!\,\prod_{r=0}^{J-1}\bigl(m-2-2r\bigr)}
\;=\;S_J(m),
\end{equation}
 Consequently the ladder
coefficient of $\Li_{m-2J}$ equals $(-1)^{\frac{m+1}{2}}S_J(m)$, which for
$m=5,9,13$ coincides exactly with the $r_{m,k}$ of \eqref{eq:Rm}, establishing
the ladder identity $F_m=R_m$. Eq.~\eqref{eq:support} holds for
$m=4\ell+1$.

\noindent\textbf{Role of the odd-index equations.}
With $c_j=1/d_j$, the sums $T_J$ defined in
\eqref{eq:TJdef} satisfy the first-order recurrence
\begin{equation}
\frac{T_J}{T_{J-1}}
=
\frac{(m-4J-1)(m-4J+1)}
{(2J)(2J+1)(m-2J)(m-2J-1)},
\qquad
T_1=\frac{m-5}{6(m-2)}.
\label{eq:TJrec}
\end{equation}
This recurrence follows from the defining sum by
substituting $c_j=1/d_j$ and using the coefficient recurrence
for $d_j$. The closed form \eqref{eq:TJ} satisfies the same
recurrence and initial condition, and therefore agrees with
the defining sum for all admissible $J$.

For $m=4\ell+1$, the factor $m-4J-1$ in the numerator of
\eqref{eq:TJrec} vanishes at $J=\ell$. Since the denominator is
nonzero throughout the odd-support window $\ell\le J\le 2\ell-1$
(where $m-2J-1\ge 1$), we obtain $T_\ell=0$ and, by successive
application of the recurrence, $T_J=0$ for all
$\ell\le J\le 2\ell-1$. Thus the odd-index vanishing conditions
in \eqref{eq:vanishing} follow from the same coefficient
structure as the even-sector conditions. They do not need
to be imposed independently.

In the matching region $J\le \ell-1$, the coefficients
\begin{equation}
\rho_{m-2J-1}
=
(-1)^{\frac{m+1}{2}}T_J
\end{equation}
reproduce the corresponding coefficients in \eqref{eq:Rm} and one has $(-1)^{\frac{m+1}{2}}=-1$
identically on the physical tower, so $\rho_{m-2J-1}=-T_J$ and
$T_1=(m-5)/[6(m-2)]$ gives $2/15$ at $m{=}17$ and $8/57$ at
$m{=}21$, matching the $\xi^3\Li_{14}$ and $\xi^3\Li_{18}$
coefficients $-2/15$ and $-8/57$ of $R_{17}$ and $R_{21}$.

\subsection{A.3 Derivation of $a_1$}

Expanding the logarithm
gives
\begin{equation} 
i_m=\sum_{n\ge1}\mathcal{J}_n/n
\end{equation}
with
\begin{equation}
\mathcal{J}_n=\int_\xi^\infty t(t^{2}-\xi^{2})^{q}e^{-nt}\,dt. 
\end{equation}
Since
\begin{equation}
e^{-(n-1)t}\le e^{-(n-1)\xi}
\end{equation}
on the domain of integration, one has
\begin{equation}
\mathcal{J}_n\le e^{-(n-1)\xi}\mathcal{J}_1
\end{equation}
term by term, so the tail is bounded by
\begin{equation}
\sum_{n\ge2}\mathcal{J}_n/n\le h(e^{-\xi})\,\mathcal{J}_1
\end{equation}
with
\begin{equation}
h(y)=\sum_{n\ge2}y^{n-1}/n=[-\ln(1-y)-y]/y\le y/[2(1-y)],
\end{equation}
hence
 \begin{equation}
i_m=\mathcal{J}_1\,[1+O(e^{-\xi})], 
\end{equation}
the mode correction exponentially
small in $q$. All factors of two are fixed by the
exact evaluation
\begin{equation}
\mathcal{J}_1=\int_\xi^\infty t(t^{2}-\xi^{2})^{q}e^{-t}dt
=\frac{2^{q+1/2}}{\sqrt{\pi}}\,\Gamma(q+1)\,\xi^{q+3/2}
K_{q+3/2}(\xi)
\label{appB:J1exact}
\end{equation}
(one integration by parts, then the integral representation of
$K_\nu$, \cite[10.32.8]{dlmf}). Its uniform large-order expansion
\cite[10.41(ii)]{dlmf} reproduces the saddle data quoted below with no
further input. The saddle outline is that the substitution
$s=t^{2}-\xi^{2}$, carrying the Jacobian factor $1/2$, turns $\mathcal{J}_1$
into
$\tfrac12\int_{0}^{\infty}s^{q}e^{-\sqrt{s+\xi^{2}}}ds$, whose saddle
equation is 
\begin{equation}
s^{2}-4q^{2}s-4q^{2}\xi^{2}=0,
\end{equation}
i.e.
$s_{*}=2q^{2}(1+\rho)$, $\rho\equiv\sqrt{1+\xi^{2}/q^{2}}$, Gaussian
determinant $|\phi''(s_{*})|^{-1/2}=2q^{3/2}(1+\rho)^{3/2}\rho^{-1/2}$,
and $\phi(s_{*})=q\ln\!\big(2q^{2}(1+\rho)\big)-q(1+\rho)$. The
prefactor Stirling-expands as displayed above. The $1/2$ enters
$i_m$ once, from this Jacobian and is already carried in
\eqref{appB:sd}. Collecting the
coefficient of $q$ yields $A(r)=0$. Collecting $O(q^{0})$ fixes the
next-to-leading constant. The $O(q^{0})$ part of the logarithmic balance is
linear in $a_1$,
\begin{equation}
A_{0}(W)+B(W)\,a_{1}=0,
\qquad
B(W)=\left.\frac{dA}{dr}\right|_{r=r_\infty}=\frac{W+2}{r_\infty},
\qquad
A_{0}(W)=-\frac{7}{2}\ln2+\frac{3}{2}\ln W+\frac{1}{2}\ln(1+W),
\label{appB:oq0}
\end{equation}
so that $a_1=-A_0(W)/B(W)$. The slope is the derivative of the $q$-coefficient
$A(r)$ of Eq.~\eqref{appB:A} and its two pieces are the $2\ln r$ term and the
$c-\ln\bigl(2(1+c)\bigr)$ term of $A(r)$ with $c=\sqrt{1+r^{2}}$, giving
$2/r_\infty$ and $r_\infty/(2+W)$, while $A_0(W)$ collects the Stirling
remainders of $\Gamma(m/2)$ and $\Gamma((m-1)/2)$ and the saddle prefactor.

 Writing $W\equiv W(2e^{-2})$, so that
$\sqrt{1+r_\infty^{2}}=1+W$ identically, one finds
\begin{equation}
\frac{W+2}{r_\infty}\,a_{1}
=\frac{7}{2}\ln 2-\frac{3}{2}\ln W-\frac{1}{2}\ln(1+W)
\qquad\Longrightarrow\qquad
a_{1}=1.445788137\ldots ,
\label{appB:a1}
\end{equation}
a closed form in $W$ paralleling $r_\infty$. The combination
$a_{1}-2r_\infty=0.0560686275\ldots$ reproduces the quoted constant of
Ref.~\cite{davidkumar}. Interestingly but expectedly, solving the exact balance equation \eqref{appB:balance} with
\eqref{appB:J1exact} at $q=100,200,400$ and extrapolating
$\xi=r_\infty q+a+b/q$ returns $a=1.4457903\ldots$, converging to
\eqref{appB:a1} at the expected $O(q^{-2})$ rate.

\subsection{A.4 Numerical determination of the angles and of the ratios}
\label{app:num}

With $u=t^{2}-\xi^{2}$, the mode integrals of Sec.~6 take the form
\begin{equation}
\mathcal{J}_n(\xi)=\int_\xi^\infty
t(t^{2}-\xi^{2})^{q}e^{-nt}\,dt
=\frac12\int_0^\infty
u^{q}e^{-n\sqrt{u+\xi^{2}}}\,du,
\qquad q=\frac{m-3}{2}.
\label{app:num:Jn}
\end{equation}
The corresponding twisted balance function is
\begin{equation}
\mathcal G_m(\xi,\theta)
=K_m\xi^{m}
-\frac{2\Omega_{m-1}}{(2\pi)^{m-1}}
\sum_{n\ge1}\frac{\cos(n\theta)}{n}\,\mathcal{J}_n(\xi).
\label{app:num:G}
\end{equation}

For $\xi>0$, the bound
$\mathcal{J}_n(\xi)\le e^{-(n-1)\xi}\mathcal{J}_1(\xi)$
gives the following explicit estimate for the omitted tail:
\begin{equation}
\sum_{n=N+1}^{\infty}\frac{\mathcal{J}_n(\xi)}{n}
\le
\frac{\mathcal{J}_1(\xi)e^{-N\xi}}
{(N+1)(1-e^{-\xi})}.
\label{app:num:tail}
\end{equation}

The birth angle is treated separately at $\xi=0$. In this
limit the mode integrals are known exactly,
\begin{equation}
\mathcal{J}_n(0)=\frac{\Gamma(m-1)}{n^{m-1}},
\end{equation}
and therefore
\begin{equation}
\sum_{n\ge1}\frac{\cos(n\theta)}{n}\mathcal{J}_n(0)
=
\Gamma(m-1)\,
\mathrm{Re}\,\mathrm{Li}_m(e^{\mathrm{i}\theta}).
\end{equation}
Thus $\theta_{b,m}$ is obtained directly as the first positive
zero of $\mathrm{Re}\,\mathrm{Li}_m(e^{\mathrm{i}\theta})$.

The leading large-$m$ behavior of $\delta_{b,m}=\pi/2-\theta_{b,m}$ follows
from two estimates. Writing
\begin{equation}
F_m(\theta)=\mathrm{Re}\,\mathrm{Li}_m(e^{\mathrm{i}\theta})
=\cos\theta+R_m(\theta)
\end{equation}
and
\begin{equation}
\eta_m\equiv\sum_{n\ge2}n^{-m}
\le2^{-m}\bigl(1+\tfrac{2}{m-1}\bigr),
\end{equation}
one has $F_m(\theta)\ge\cos\theta-\eta_m>0$ for
$0\le\theta\le\pi/2-2\eta_m$, since
$\sin(2\eta_m)>\eta_m$ for $m\ge5$.
Thus the first positive zero obeys
$0<\delta_{b,m}\le2\eta_m$.

On the terminal interval
$[\pi/2-2\eta_m,\pi/2]$, the derivative
\begin{equation}
F_m'(\theta)=-\mathrm{Im}\,\mathrm{Li}_{m-1}(e^{\mathrm{i}\theta})
\end{equation}
is bounded away from zero. In fact, with $\beta_D$ denoting
the Dirichlet beta function and $\eta_D(s)=(1-2^{1-s})\zeta(s)$
the Dirichlet eta function, one has
\begin{equation}
F_m(\pi/2)=-2^{-m}\eta_D(m),\qquad
F_m'(\pi/2)=-\beta_D(m-1),
\end{equation}
and $\lvert F_m''(\theta)\rvert\le\zeta(m-2)$. Consequently,
\begin{equation}
\bigl\lvert F_m'(\theta)\bigr\rvert
\ge\beta_D(m-1)-2\zeta(m-2)\eta_m
\ge\beta_D(4)-2\zeta(3)\eta_5>0,
\end{equation}
so the zero is unique on
$[\pi/2-2\eta_m,\pi/2]$ and coincides with the first
positive zero. Taylor's theorem about $\theta=\pi/2$ then gives
\begin{equation}
\Bigl\lvert\delta_{b,m}
-\frac{\eta_D(m)}{\beta_D(m-1)}\,2^{-m}\Bigr\rvert
\le
\frac{\zeta(m-2)}
{\beta_D(m-1)-2\zeta(m-2)\eta_m}
\;\frac{(2\eta_m)^2}{2}.
\label{app:num:birthbound}
\end{equation}
Since $\eta_D(m)\to1$ and $\beta_D(m-1)\to1$, this implies
\begin{equation}
\delta_{b,m}=2^{-m}\bigl(1+O(2^{-m})\bigr),
\qquad
\lim_{m\to\infty}
\frac{\delta_{b,m}}{\delta_{b,m+4}}=16.
\end{equation}
The tabulated values verify the bound,
$2^{m}\delta_{b,m}=0.98142$, $0.99824$, $0.99988$,
$0.9999924$, $0.99999952$ for
$m=5,9,13,17,21$, respectively. The relative deviation
from the leading asymptotic value decreases approximately
by a factor $2^{-4}$ per rung for the larger values of $m$.

The distinguished roots $\xi_m$ at $\theta=0$ are obtained
from $\mathcal G_m(\xi,0)=0$. On the physical
$m=4\ell+1$ rungs, this equation is proportional to
$R_m(\xi)=0$, so that the same roots follow from the
polylogarithmic remainder.

The collapse pair $(\xi_m^*,\theta_m^*)$ is determined
by solving the two-equation system
\begin{equation}
\mathcal G_m(\xi,\theta)=0,
\qquad
\partial_\xi\mathcal G_m(\xi,\theta)=0,
\label{app:num:collapse}
\end{equation}
using Newton iteration. On the physical rungs this is
equivalent to the double-zero conditions
$R_m=\partial_\xi R_m=0$.

The two ratio families discussed in Sec.~6.1 are
\begin{equation}
\rho^{(b)}_m=
\frac{\pi/2-\theta_{b,m}}
{\pi/2-\theta_{b,m+4}},
\qquad
\rho^{(*)}_m=
\frac{\pi/2-\theta_m^{*}}
{\pi/2-\theta_{m+4}^{*}}.
\label{app:num:ratios}
\end{equation}
Using the unrounded numerical angles, we obtain
\begin{equation}
\begin{aligned}
\rho^{(b)}_m
&=15.73037,\;15.97370,\;15.99821,\;15.99989,\\
\rho^{(*)}_m
&=18.67558,\;18.89552,\;18.92580,\;18.93567,
\end{aligned}
\qquad m=5,9,13,17.
\end{equation}

\section*{Acknowledgments}
The author wishes to thank S.~Kumar for his useful comments.

\section*{Declarations}
\textbf{Data availability.} This work has no associated data.\\
\textbf{Competing interests.} The author declares no competing interests.\\
\textbf{Software.} Numerical computations were performed with Python (\texttt{mpmath}, \texttt{sympy}).


\begin{thebibliography}{99}
\bibitem{rw86} A.~Roberge and N.~Weiss, Gauge theories with imaginary chemical
  potential and the phases of QCD, Nucl.\ Phys.\ B 275 (1986) 734-745.
  
\bibitem{azm24} T.~Azuma and T.~Morita, A scaling relation, $\mathbb{Z}_m$-type
  deconfinement phases, and imaginary chemical potentials in finite
  temperature large-$N$ gauge theories, Prog.\ Theor.\ Exp.\ Phys.\ 2024, 093B03, 
  doi:10.1093/ptep/ptae130.
  
\bibitem{psn99} A.~C.~Petkou and M.~B.~Silva~Neto, On the free energy of
  three-dimensional CFTs and polylogarithms, Phys.\ Lett.\ B 456 (1999) 147.
  
\bibitem{prd62} H.~R.~Christiansen, A.~C.~Petkou, M.~B.~Silva~Neto et al.,
On the thermodynamics of the (2+1)-dimensional Gross--Neveu model with complex
  chemical potential, Phys.\ Rev.\ D 62 (2000) 025018.
  
\bibitem{FPV16}
E.~G. Filothodoros, A.~C. Petkou, and N.~D. Vlachos,
\newblock $3d$ fermion-boson map with imaginary chemical potential,
\newblock \textit{Phys. Rev. D} \textbf{95} (2017), no.~6 065029.

\bibitem{FPV19}
Evangelos G. Filothodoros, Anastasios C. Petkou, Nicholas D. Vlachos,
\newblock The fermion–boson map for large d,
\newblock \textit{Nuclear Physics B} \textbf{941} (2019) 195.
  
\bibitem{LiPetkou2026}
S. Li and A. C. Petkou,
``Dimensional uplifts of thermal two-point functions and higher-derivative CFTs,''
arXiv:2610.08925 [hep-th] (2026).

\bibitem{GrozdanovVrbica2026}
S.~Grozdanov and V.~Vrbica,
``Thermal field theory correlators in the large-$N$ limit and the spectral duality relation,''
JHEP \textbf{02} (2026) 106

\bibitem{BarratEtAl2026}
J. Barrat, D. N. Bozkurt, E. Marchetto,
A. Miscioscia, and E. Pomoni,
``Analytic thermal bootstrap in momentum space:
From thermal OPE to QNMs,''
arXiv:2607.24919 [hep-th] (2026).

\bibitem{Filothodoros2026}
Filothodoros, E.G. Discrete Laplacian structure and kernel reduction of the gap equation in odd-dimensional large-N vector models at imaginary chemical potential. Eur. Phys. J. C \textbf{86}, 1199 (2026).

\bibitem{dl78} A.~D'Adda, M.~L{\"u}scher and P.~Di~Vecchia, A $1/n$ expandable
  series of nonlinear sigma models with instantons, Nucl.\ Phys.\ B 146 (1978) 63-76.
  
\bibitem{aze80} I.~Ya.~Aref'eva and S.~I.~Azakov, Renormalization and phase
  transition in the quantum $\mathbb{CP}^{N-1}$ ($d=2,3$), Nucl.\ Phys.\ B 162 (1980) 298--310.
  
  \bibitem{davidkumar}
David, J.R., Kumar, S. One point functions in large N vector models at finite chemical potential. J. High Energ. Phys. 2025, \textbf{080} (2025), doi:10.1007/JHEP01(2025)080.

  
\bibitem{kap23} J.~I.~Kapusta and C.~Gale, Finite-Temperature Field Theory:
Principles and Applications, 2nd ed. (Cambridge, 2006).

\bibitem{Strang}
G.~Strang, \emph{Introduction to Linear Algebra}, 5th~ed.,Wellesley-Cambridge Press, (2016).

\bibitem{Fol99}
G.~B. Folland,
\newblock \textit{Real Analysis: Modern Techniques and Their Applications},
2nd ed., John Wiley \& Sons (1999).


\bibitem{Zagier1}
D.~Zagier,
\newblock The Bloch-Wigner-Ramakrishnan polylogarithm function,
\newblock \textit{Math. Ann.} \textbf{286} (1990), no.~1-3 613–624.

\bibitem{Zagier2}
D.~Zagier,
\newblock The dilogarithm function,
\newblock In \textit{Frontiers in Number Theory, Physics and Geometry II},
P. Cartier, B. Julia, P. Moussa, P. Vanhove (eds.),
Springer-Verlag, Berlin-Heidelberg-New York (2006) 3–65.

\bibitem{Lewin82}
L.~Lewin,
\newblock Polylogarithms and Associated Functions,
\newblock (North-Holland, 1981).

\bibitem{Rama86}
D.~Ramakrishnan,
\newblock Analogs of the {B}loch--{W}igner function for higher polylogarithms,
\newblock in: Applications of Algebraic $K$-Theory to Algebraic Geometry and Number Theory,
\newblock Contemp. Math. \textbf{55} (Amer. Math. Soc., Providence, R.I., 1986) 371--376.



\bibitem{boy18} K.~N.~Boyadzhiev, Notes on the Binomial Transform Theory and
  Table with Appendix on Stirling Transform (World Scientific, 2018).
  
\bibitem{tanguay10}
J.~Tanguay, M.~Gil, D.~J.~Jeffrey and S.~R.~Valluri,
``D-dimensional Bose gases and the Lambert W function,''
J.~Math.~Phys.~{\bf 51}, 123303 (2010).

\bibitem{dlmf}
F.~W.~J.~Olver, D.~W.~Lozier, R.~F.~Boisvert and C.~W.~Clark (eds.),
\newblock NIST Handbook of Mathematical Functions,
\newblock (Cambridge University Press, 2010).


\bibitem{SingleVP}
Anastasios C. Petkou,
\newblock Thermal one-point functions and single-valued polylogarithms,
\newblock \textit{Physics Letters B} \textbf{820} (2021) 136467.

\bibitem{Karydas2025}
Karydas, M., Li, S., Petkou, A.C. \textit{et al.},
\newblock The thermal representation of conformal ladder integrals,
\newblock \textit{J. High Energ. Phys. 2025} \textbf{112} (2025).


\bibitem{Stergiou}
Petkou, Anastasios C. and Stergiou, Andreas,
\newblock Dynamics of Finite-Temperature CFTs from OPE Inversion Formulas,
\newblock \textit{Phys. Rev. Lett.} \textbf{121} (2018) 071602.

\bibitem{ili18} L.~V.~Iliesiu, M.~Kolo\u{g}lu, R.~Mahajan et al., The conformal
  bootstrap at finite temperature, J.\ High Energ.\ Phys.\ 2018, 070 (2018).
 
  
\bibitem{bar25} J.~Barrat, E.~Marchetto, A.~Miscioscia and E.~Pomoni, Thermal
  bootstrap for the critical $O(N)$ model, Phys.\ Rev.\ Lett.\ 134 (2025) 211604.
  
\bibitem{bbm26} J.~Barrat, D.~N.~Bozkurt, E.~Marchetto, A.~Miscioscia and
  E.~Pomoni, The analytic bootstrap at finite temperature,
  J.\ High Energ.\ Phys.\ 2026, 104 (2026).


\bibitem{Cor96}
R.~M. Corless, G.~H. Gonnet, D.~E.~G. Hare, D.~J. Jeffrey, D.~E. Knuth,
\newblock On the Lambert {W} function,
\newblock \textit{Adv. Comput. Math.} \textbf{5} (1996) 329--359.


\bibitem{dk26} J.~R.~David and S.~Kumar, High to low temperature: $O(N)$
  model at large $N$, J.\ High Energ.\ Phys.\ 2026, 194 (2026).

  
\bibitem{dk23} J.~R.~David and S.~Kumar, Thermal one-point functions: CFTs with fermions, large $d$ and large spin, J.\ High Energ.\ Phys.\ 2023, 143 (2023).

\bibitem{dk25b} J.~R.~David and S.~Kumar, The large $N$ vector model on
  $S^1\times S^2$, J.\ High Energ.\ Phys.\ 2025, 169 (2025).
  

\end{thebibliography}
\end{document}